\documentclass[aps,pra,reprint,superscriptaddress,nofootinbib,longbibliography]{revtex4-2}
\usepackage[T1]{fontenc}
\usepackage{amsmath,amssymb,mathtools,bm,braket,graphicx}
\usepackage{booktabs}
\usepackage{siunitx}
\usepackage[colorlinks=true,citecolor=blue,linkcolor=magenta]{hyperref}
\newcommand{\Tr}{\operatorname{Tr}}
\newcommand{\cH}{\mathcal H}

\newcommand{\id}{\mathbb I}

\newcommand{\Coff}{\mathcal C^{(4)}_{\rm off}}
\newcommand{\Cdiag}{\mathcal C^{(4)}_{\rm diag}}
\newcommand{\SNR}{\mathrm{SNR}}
\newcommand{\RMSE}{\mathrm{RMSE}}
\makeatletter
\renewcommand{\p@subsection}{}
\renewcommand{\p@subsubsection}{}
\makeatother

\begin{document}
\title{Coherent-core simulation of out-of-time-order correlators}

\author{Pablo Bermejo}
\affiliation{Donostia International Physics Center, Paseo Manuel de Lardizabal 4, E-20018 San Sebasti\'an, Spain}
\affiliation{Department of Applied Physics, University of the Basque
Country (UPV/EHU), 20018 San Sebastián, Spain}

\author{M. Cerezo}
\thanks{cerezo@lanl.gov}
\affiliation{Information Sciences, Los Alamos National Laboratory, Los Alamos, NM 87545, USA}

\begin{abstract}
Here we use our recently introduced coherent-core simulation (CCS) framework to calculate first- and second-order out-of-time-order correlators (OTOCs) for the two-dimensional quantum circuits implemented on Google's Willow quantum processor [Nature 646, 825 (2025)]. Our approach is based on retaining quantum coherence within a subset of qubits selected according to their relevance to the correlator, while accounting for the influence of the remaining qubits through correlated stochastic fields. For the $40$-qubit first-order OTOCs, we achieve a signal-to-noise ratio (SNR) of $13.93$, outperforming Willow and previously reported classical simulations while reducing the reported classical runtime by a factor of $3000$ using only four CPU threads and $1.33$~GiB of memory. For the off-diagonal second-order OTOCs, we achieve an SNR of $8.20$, compared to $1.1$ and $3.9$ for the reported classical simulations and Willow, respectively. Furthermore, we reproduce the fluctuations of the $65$-qubit off-diagonal second-order OTOCs with an SNR of $2.24$ against the experimental data, in a regime for which a practical quantum advantage was claimed, despite the limitations of the original benchmarking protocol relying on finite Pauli averages. For the $95$-qubit Pauli-averaged first-order OTOCs, CCS achieves an SNR of $11.16$ against conventional Monte Carlo, compared with the reported experimental one of $3.5$, and $20.62$ against a statistically more precise reference. Our results challenge previous estimates of the computational cost of simulating higher-order OTOCs and motivate a reassessment of their use in establishing quantum advantage.
\end{abstract}
\maketitle

\section{Introduction}
Out-of-time-order correlators (OTOCs) characterize the spreading of quantum information through a many-body system~\cite{larkin1969quasiclassical,swingle2018unscrambling,nahum2018operator,von2018operator}. Recently, the measurement of OTOCs has attracted considerable interest due to their promise for demonstrating a practical quantum advantage~\cite{google2025observation,zhang2025quantum}. Of particular importance are higher-order OTOCs, which probe quantum interference between different contributions to operator spreading and can thus reveal information about the dynamics that is not accessible through first-order OTOCs.

\begin{figure*}[t]
    \centering
    \includegraphics[width=1\linewidth]{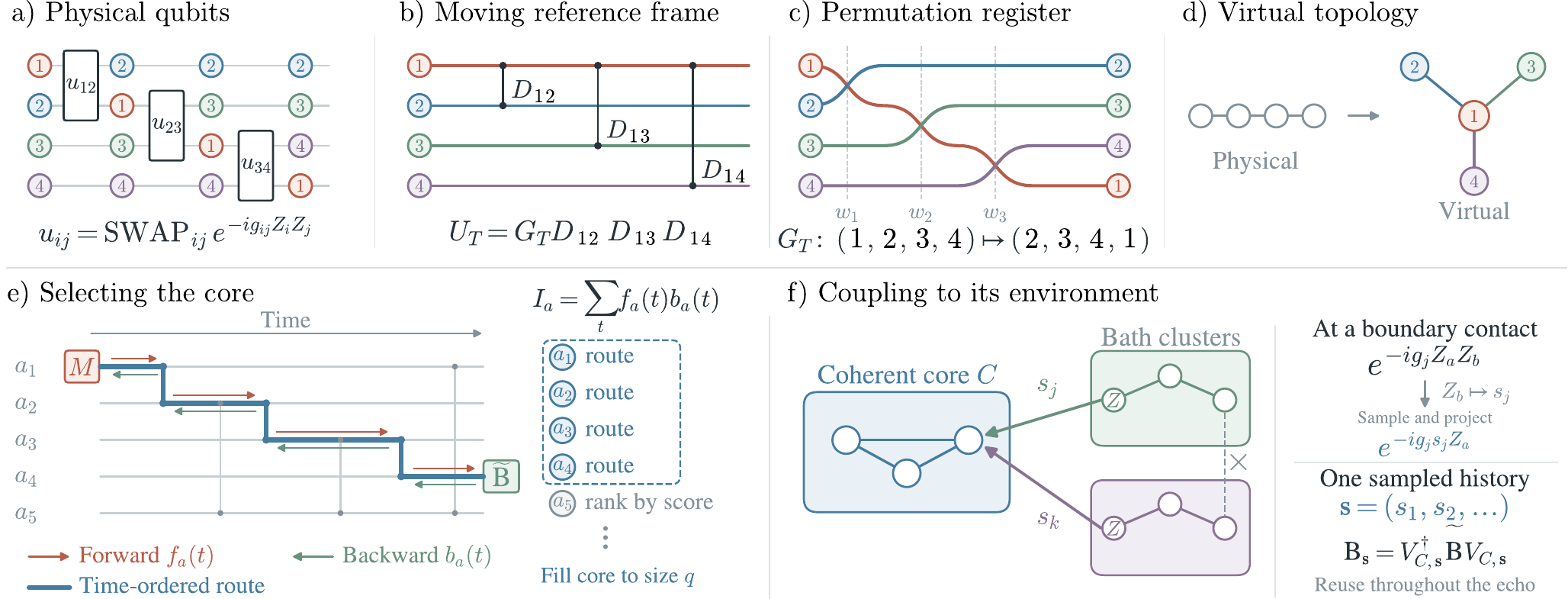}
\caption{Coherent-core simulation of OTOCs. (a) Illustration of a circuit with nearest-neighbor two-qubit gates, each decomposed into a SWAP and a diagonal interaction. (b) In the moving reference frame, the SWAP gates are absorbed into a relabeling of the qubits, leaving only the diagonal interactions. (c) The permutations generated by the SWAP gates are tracked classically. (d) The connectivity of the interactions in the moving reference frame, which we refer to as the virtual topology, generally differs from the physical connectivity of the quantum processor. (e) Construction of the coherent core. We propagate influence weights forward from the probe $M$ and backward from the transformed butterfly $\widetilde B$. The core initially includes the qubits supporting these operators and those along time-ordered paths connecting them, and is enlarged according to the scores $I_a$ until the desired size $q$ is reached. (f) Coupling the coherent core to its environment. The remaining qubits are partitioned into clusters within which we retain the quantum dynamics. At each core--bath contact, we sample and project the bath qubit onto a local $Z$ eigenstate according to the Born probabilities and apply the corresponding conditional rotation to the core. The resulting history of stochastic fields is reused throughout the forward and backward evolutions entering the OTOC calculation.}
    \label{fig:mrf}
\end{figure*}

In the recent experiment of Ref.~\cite{google2025observation}, first- and second-order OTOCs were measured on Google's Willow processor for two-dimensional random quantum circuits. Therein, the authors went to great lengths to reproduce the experimental results classically, employing matrix product states, neural quantum states, Clifford expansions, truncated Pauli propagation, and several Monte Carlo methods. While cached and tensor-network Monte Carlo simulations showed some success in predicting first-order OTOCs, the classical simulation of second-order OTOCs proved considerably more challenging. Furthermore, subsequent work showed that the large amount of entanglement generated during the evolution also limits the performance of tensor-network methods based on belief propagation~\cite{bermejo2026tensor}.
Despite recent progress in developing classical algorithms for OTOCs in one-dimensional random quantum circuits~\cite{mele2026towards,liu2026efficient,suchsland2026local,lewis2026provably} and for ensemble-averaged OTOCs~\cite{anand2026learning}, predicting individual higher-order OTOCs in two-dimensional circuits remains a challenging task. Taken together, these results suggest that classically reproducing the experimental results may require a qualitatively different approach to simulating dynamics.

Here we tackle this problem using the coherent-core simulation (CCS) framework introduced in our companion paper~\cite{bermejo2026coherent}. The basic idea of CCS is to examine how the quantity of interest arises from the interactions between different degrees of freedom during the evolution. This guides our choice of a representation of the dynamics, a subsystem within which quantum coherence is retained, and an approximation to the influence of its environment. We show that this approach allows us to reproduce both first- and second-order OTOCs of the original $40$-qubit circuits with substantially higher signal-to-noise ratios than those achieved by Willow and previously reported classical simulations, while dramatically reducing the computational resources required for their classical calculation. More importantly, CCS reproduces the fluctuations of the experimental $65$-qubit second-order OTOCs, a regime for which a practical quantum advantage was claimed. For the $95$-qubit first-order OTOCs, CCS improves upon the agreement with experiment of previously reported classical simulations.
\section{Results}
\subsection{First- and second-order OTOCs}
Following the setting of~\cite{google2025observation}, we consider a system of $n$ qubits initialized in the state $\ket{0_n}=\ket{0}^{\otimes n}$. Let $U_T=u_T\cdots u_1$ be the scrambling circuit, consisting of alternating layers of random single-qubit rotations and nearest-neighbor iSWAP-like gates. We denote the probe by $M=Z_i$ and the butterfly by $B$, the latter being a product of Pauli-$X$ operators.

The first- and second-order OTOCs (denoted OTOC$^{(1)}$ and OTOC$^{(2)}$, respectively) are
\begin{align}
    \mathcal C^{(2k)}&=\bra{0_n}[B(T)M]^{2k}\ket{0_n},\quad k=1,2\,,
    \label{eq:echo}
\end{align}
for $B(T)=U_T^\dagger B U_T$.
Since $M\ket{0_n}=\ket{0_n}$, these quantities are obtained by measuring $M$ after applying $B(T)$ and $B(T)MB(T)$ to $\ket{0_n}$, respectively. We also consider the Pauli-averaged correlators $\mathcal C_{\rm diag}^{(2k)}$, obtained by averaging over Pauli insertions in the scrambling circuit (for more details, see the Methods section). Of particular interest is the off-diagonal contribution to the second-order OTOC,
\begin{equation}
    \Coff=\mathcal C^{(4)}-\Cdiag,
    \label{eq:off}
\end{equation}
which probes the interference contributions removed by Pauli averaging. Indeed, it is precisely Eq.~\eqref{eq:off} that is reported for the second-order benchmarks in Ref.~\cite{google2025observation}, and thus the focus of our second-order calculations.

\subsection{Constructing the coherent core}
The starting point of CCS is the observation that not all quantum correlations generated during the evolution of a system are equally relevant to the quantity one wishes to compute. Following Ref.~\cite{bermejo2026coherent}, we seek to partition the system into two subsystems. Within one of them, which we call the coherent core, we retain the joint quantum dynamics, while the other is treated as an environment whose influence we account for at a lower computational cost. The construction of the coherent core involves two closely related steps. First, we choose a representation of the dynamics that facilitates the identification of the degrees of freedom relevant to the quantity of interest. Then, within this representation, we select the subset of qubits that will constitute the core. For the calculation of OTOCs, these choices are guided by the propagation of quantum information between the probe and butterfly.

Thus, our first step is finding a suitable representation of the dynamics. For this purpose, we exploit the fact that the two-qubit gates of the experiment can be decomposed as $u_t=w_t e^{-ih_t}$, where $w_t$ is a SWAP gate and $h_t$ is diagonal in the computational basis. For the single-qubit gates we take $w_t=\id$ and write $u_t=e^{-ih_t}$. Defining $G_t=w_t\cdots w_1$ with $G_0=\id$, we have
\begin{equation}
    U_t=G_tV_t,\qquad
    V_t=e^{-i\widetilde h_t}\cdots e^{-i\widetilde h_1},
    \label{eq:frame}
\end{equation}
where $\widetilde h_t=G_{t-1}^\dagger h_tG_{t-1}$. The intuition behind this change of representation is that, rather than applying a SWAP gate to the quantum state, we can simply keep track of how it permutes the qubit labels. As such, a given qubit label no longer refers to a fixed physical site of the quantum processor, but instead follows the sequence of permutations generated by the SWAP gates (see Fig.~\ref{fig:mrf}).

Consider now a two-qubit gate acting on physical sites $\ell$ and $\ell'$ at step $t$. In this moving reference frame, the diagonal part of this gate acts on the qubits that occupy these sites after the preceding permutations. More precisely, defining $a$ and $b$ through
\begin{equation}
    G_{t-1}^\dagger Z_\ell G_{t-1}=Z_a,\qquad
    G_{t-1}^\dagger Z_{\ell'} G_{t-1}=Z_b,
\end{equation}
the transformed two-qubit interaction takes the form $e^{-ig_t Z_aZ_b}$, with the remaining single-qubit diagonal factors included in the single-qubit evolution (see the Methods section for more details). Thus, as schematically shown in Fig.~\ref{fig:mrf}, while the original circuit consists of gates acting on nearest-neighbor sites of a two-dimensional lattice, the interactions in the moving reference frame need not respect this geometry. To differentiate the original hardware topology from the one obtained after accounting for the SWAP gates, we refer to the latter as the virtual topology.

Next, we must also transform the butterfly operator onto the virtual topology. Substituting Eq.~\eqref{eq:frame} into the expression for the evolved butterfly, we obtain
\begin{equation}
    B(T)=V_T^\dagger\widetilde B V_T,\qquad
    \widetilde B=G_T^\dagger BG_T.
\end{equation}
Since $G_T$ is a permutation, $\widetilde B$ has the same Pauli weight as $B$, albeit generally supported on a different set of qubits. The probe $M$, which is inserted at the beginning of the evolution, remains unchanged as $G_0=\id$. We can therefore calculate the OTOCs by considering the propagation of information between $M$ and $\widetilde B$ along the virtual topology, without explicitly applying any SWAP gates to the quantum state. Note that no approximation has been made thus far.

Having defined a more convenient representation of the dynamics, we now seek to identify the qubits that participate most prominently in the propagation of information between the probe and the transformed butterfly. Let $C$ denote a subset of $q$ qubits in the moving reference frame and $E$ the remaining $n-q$ qubits, such that $\cH=\cH_C\otimes\cH_E$. While it is natural to include in $C$ the qubits on which $M$ and $\widetilde B$ act, it is less clear which of the remaining qubits should be included. In particular, simply considering the connectivity of the virtual topology is not sufficient, as the order in which the interactions occur determines the paths along which information can propagate.

Therefore, to guide our construction of the coherent core, we associate two time-dependent influence weights, $f_a(t)$ and $b_a(t)$, with each qubit $a$. We initialize the forward weights to one on the probe qubit and zero elsewhere, and propagate them forward in time according to the sequence of interactions in $V_T$. Similarly, we initialize the backward weights to one on each of the qubits on which $\widetilde B$ acts and zero elsewhere, and propagate them backward in time. In both cases, whenever two qubits interact, influence can be transferred between them. We use a factor of $1/2$ for this transfer so as to favor paths involving fewer interactions. This factor is simply a heuristic used to select the coherent core and is not related to the strength of the interactions between the qubits.

Intuitively, a large value of $f_a(t)$ indicates that information originating at the probe can readily reach qubit $a$ by time $t$, whereas a large value of $b_a(t)$ indicates that information encoded in this qubit at time $t$ can readily reach the butterfly. We thus quantify the relevance of each qubit to the propagation of information between the probe and butterfly by computing the overlap between these weights over the duration of the circuit,
\begin{equation}
    I_a=\sum_t f_a(t)b_a(t).
    \label{eq:selector}
\end{equation}
To construct a coherent core of size $q$, we first include the qubits on which the probe and transformed butterfly act, together with qubits along time-ordered paths connecting them. We then include the remaining qubits in decreasing order of their scores $I_a$ until the desired core size is reached. As illustrated in Fig.~\ref{fig:mrf}, the qubits selected in this manner need not constitute a spatially contiguous region of the quantum processor.

\begin{figure*}[t]
    \centering
    \includegraphics[width=0.93\linewidth]{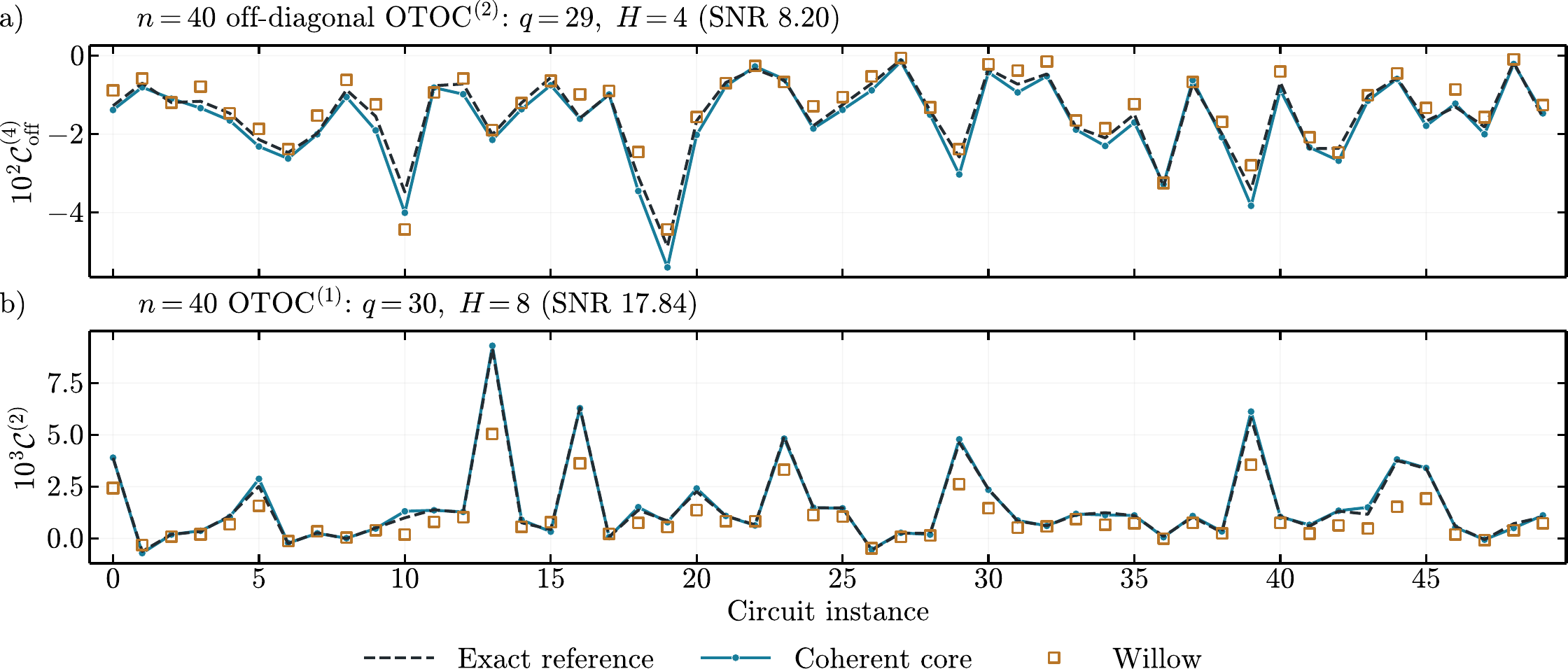}
    \caption{Coherent-core simulation of first- and second-order OTOCs for the original $n=40$ qubit circuits of Ref.~\cite{google2025observation}. (a) Off-diagonal second-order OTOCs obtained using a coherent core of $q=29$ qubits, $H=4$ bath histories, and $D=16384$ Pauli pairs for the diagonal subtraction. (b) First-order OTOCs obtained using $q=30$ and $H=8$. In both panels, we compare our predictions (blue) with the published classical reference values (black dashed lines) and the measurements obtained on Willow (orange squares). Each panel contains all $50$ circuit realizations. CCS reproduces both the magnitude of the correlators and their fluctuations across circuit realizations without any rescaling of the predictions, achieving SNRs of $8.20$ and $17.84$ for the second- and first-order OTOCs, respectively.}
    \label{fig:results}
\end{figure*}

Finally, we partition the qubits outside the coherent core into smaller clusters according to their mutual connectivity in the transformed circuit. The rationale behind this partition is to retain some of the quantum correlations generated within the environment without having to simulate its full quantum dynamics. In the main benchmarks we restrict these clusters to contain at most four qubits; in the Supplementary Information (SI)~\ref{app:history-convergence} we also consider a single cluster comprising the entire bath. We next discuss how the dynamics of these clusters enters the simulation of the coherent core.

\subsection{Coupling the core to its environment}
The previous change of representation also simplifies the interactions between the coherent core and its environment. For $a\in C$ and $b\in B$, we can write a boundary interaction as
\begin{equation}
    e^{-ig_t Z_aZ_b}
    =\sum_{s=\pm1}e^{-ig_t s Z_a}\otimes P_b^s,
    \label{eq:conditional-gate}
\end{equation}
where $P_b^s=(\id+sZ_b)/2$. This suggests describing the influence of the bath through fluctuating $Z$ fields acting on the core. Starting from the all-zero state, we evolve each bath cluster under its internal gates. At a contact with the core we sample a value $s$ according to the Born probabilities of $P_b^s$, project the cluster onto the corresponding eigenspace, and apply the rotation $e^{-ig_ts Z_a}$ to the core. At a contact between two bath clusters we similarly project the two interacting qubits onto local $Z$ eigenstates. Conditioned on both outcomes, the $ZZ$ interaction contributes only a phase. In this way we can sample the clusters independently, while retaining correlations between successive outcomes within each cluster. This procedure is schematically shown in Fig.~\ref{fig:mrf}.

Then, we define a  history, denoted by $\boldsymbol{s}$, as a tuple containing the outcomes of all these projections. Each history determines a unitary $V_{C,\boldsymbol{s}}$ acting on the core. Importantly, in calculating the OTOCs we use the same history in every occurrence of the scrambling evolution and its inverse. Thus, defining
\begin{equation}
    B_{\boldsymbol{s}}(T)=
    V_{C,\boldsymbol{s}}^\dagger\widetilde B V_{C,\boldsymbol{s}},
    \label{eq:conditional-butterfly}
\end{equation}
we estimate the full correlators as
\begin{equation}
    \widehat{\mathcal C}^{(2k)}_{C,H}=
    \frac{1}{H}\sum_{h=1}^{H}
    \bra{0_C}[B_{\boldsymbol{s}_h}(T)M]^{2k}\ket{0_C},
    \label{eq:estimator}
\end{equation}
where $H$ is the number of histories. This construction preserves the cancellation between forward and backward evolutions in the absence of operator insertions, as well as $B_{\boldsymbol{s}}(T)^2=\id$ for each history in exact arithmetic. Our description of the bath retains correlations between the stochastic fields acting on the core at different times, but neglects quantum interference between different histories. Increasing the number of histories thus improves our sampling of the bath fluctuations, whereas accounting for the neglected quantum correlations requires either enlarging the coherent core or refining the description of its environment. For the calculation of $\Coff$, we separately estimate $\Cdiag$ by sampling from an approximate distribution of the squared Pauli coefficients of the butterfly evolved back to the insertion cut.

The computational cost of the coherent propagation scales as $O(kH L_C2^q)$, where $L_C$ is the number of gates in one conditional forward evolution. For a fixed bath cluster size, generating one history requires work linear in the number of bath gates and contacts, apart from the cost of constructing the partition. We sample the histories using scrambled Sobol sequences~\cite{sobol1967distribution}. In our CPU implementation we further reduce the memory required to store the core statevector by using blockwise INT8 storage, with gate operations performed in single precision. Further details on the sampling, Pauli averaging and numerical implementations are given in the Methods section.

\begin{table*}[t]
    \centering
    \small
    \setlength{\tabcolsep}{3.1pt}
    \begin{tabular}{lllrrrrrrrrr}
        \toprule
        $n$ & OTOC & Reference & $q$ & $H$ & $D$
        & SNR$_{\rm CCS}$ & SNR$_{\rm TNMC}$
        & SNR$_{\rm Willow}$ & RMSE
        & Time (s) & Mem. (GiB) \\
        \midrule
        40 & First order & Exact
        & 29 & 4 & --
        & 13.93 & 5.3 & 5.4
        & $1.64\times10^{-4}$ & 166.6 & 1.33 \\

        40 & First order & Exact
        & 30 & 4 & --
        & 14.26 & 5.3 & 5.4
        & $1.45\times10^{-4}$ & 357.4 & 2.39 \\

        40 & First order & Exact
        & 30 & 8 & --
        & 17.84 & 5.3 & 5.4
        & $1.17\times10^{-4}$ & 684.8 & 2.39 \\

        40 & Second order & Classical
        & 29 & 4 & 16384
        & 8.20 & 1.1 & 3.9
        & $2.06\times10^{-3}$ & 230.8 & 1.33 \\

        40 & Second order (GPU) & Classical
        & 28 & 4 & 16384
        & 7.28 & 1.1 & 3.9
        & $2.24\times10^{-3}$ & 11.9 & 2.00 \\
        \midrule

        65 & Second order & Willow
        & 28 & 16 & 4096
        & 1.961 & -- & --
        & $1.370\times10^{-2}$ & 467.7 & 0.84 \\

        65 & Second order & Willow
        & 30 & 16 & 4096
        & 2.030 & -- & --
        & $1.283\times10^{-2}$ & 1912.2 & 2.46 \\

        65 & Second order & Willow
        & 34 & 4 & 4096
        & 1.895 & -- & --
        & $1.142\times10^{-2}$ & 4762.7 & 34.33 \\

        65 & Second order (CV) & Willow
        & 24 & 4 & 4096
        & 2.240 & -- & --
        & $2.069\times10^{-2}$ & $151$ & $0.29$ \\
        \midrule

        95 & First order (diag.) & MC (orig.)
        & -- & -- & --
        & 11.16 & -- & --
        & $9.15\times10^{-5}$ & 2.13 & 0.60 \\

        95 & First order (diag.) & MC (new)
        & -- & -- & --
        & 20.62 & -- & --
        & $5.05\times10^{-5}$ & 2.13 & 0.60 \\

        95 & First order & Willow
        & 32 & 4 & --
        & 0.924 & 0.748 & --
        & $4.97\times10^{-3}$ & 1367.3 & 8.84 \\

        95 & First order (blocks) & Willow
        & -- & -- & --
        & 1.235 & 0.748 & --
        & $1.283\times10^{-3}$ & 35.47 & 0.70 \\

        \bottomrule
    \end{tabular}
   \caption{Selected CCS results for first- and second-order OTOCs ($50$ circuits each). Second-order values refer to the off-diagonal correlator. References are exact simulations at $40$ qubits and experimental data at $65$ and $95$ qubits, except for the Pauli-averaged rows, which compare the same
    CCS prediction against two classical MC references. The Willow SNR of $3.5$ refers to a separate MC reference. TNMC denotes the method of Ref.~\cite{google2025observation}, and CV denotes CCS with nested-core control variates and conditional bath integration. CPU times are median elapsed times per circuit, whereas GPU times are averaged over all circuits. CV resources are estimated from individual kernels.  Coherent-block timings exclude the precomputed Walsh contribution. Further details and the complete CPU sweep are    provided in~\ref{app:complete-results}.}
    \label{tab:results}
\end{table*}

\subsection{Classical simulation of the 40-qubit experiments}
We first consider the $27$-cycle first-order and $22$-cycle second-order OTOC benchmarks, each comprising $50$ circuits on $40$ qubits~\cite{google2025observation,GoogleEchoesData}. To compare our results with those of Ref.~\cite{google2025observation}, we use the same definition of the SNR. For an array of correlators $\mathcal C$ we define $\mathcal C^{\rm s}=(\mathcal C-\overline{\mathcal C})/\sigma(\mathcal C)$, where the overbar and $\sigma$ denote the mean and standard deviation across the circuit realizations. The SNR between a prediction and a reference is then
\begin{equation}
    \SNR=\left[\overline{(\mathcal C^{\rm s}_{\rm CCS}
    -\mathcal C^{\rm s}_{\rm ref})^2}\right]^{-1/2}
    =\frac{1}{\sqrt{2(1-\rho)}},
    \label{eq:snr}
\end{equation}
where $\rho$ is the Pearson correlation coefficient. Since the SNR is insensitive to a shift and a positive rescaling of the predictions, we also report the root-mean-square error (RMSE) in the unstandardized values.

Figure~\ref{fig:results} shows that CCS reproduces the fluctuations between the individual circuit realizations for both orders of the OTOC. The SNRs reported for the first-order OTOCs in Ref.~\cite{google2025observation} are $5.3$ for cached Monte Carlo (TNMC) and $5.4$ for Willow. With a coherent core of $29$ qubits and four bath histories, we obtain an SNR of $13.93$ in less than three minutes per circuit using four CPU threads and a median peak memory of $1.33$~GiB (Table~\ref{tab:results}). The cached Monte Carlo simulations required six days per circuit on an NVIDIA H100 GPU. Thus, for the same benchmark, we obtain a higher SNR while reducing the reported wall-clock time by a factor of approximately $3000$. By increasing the core size to $30$ qubits and using eight bath histories we further increase the SNR to $17.84$.

For the off-diagonal second-order OTOCs, the best SNR obtained with CCS is $8.20$, compared to the reported cached Monte Carlo and Willow values of $1.1$ and $3.9$, respectively. This calculation uses $q=29$ qubits, four bath histories and $D=16384$ Pauli pairs in the subtraction, taking approximately four minutes per circuit on four CPU threads. Interestingly, the classical reference values reported in Ref.~\cite{google2025observation} are obtained using only $20$ Pauli pairs, whose identities are not disclosed in the data release. Thus, the discrepancy between our predictions and the reference values reflects both the error in CCS and the statistical uncertainty of the reference itself. We will return to this point below. Increasing the number of Pauli pairs in our calculation from $4096$ to $16384$ improves the SNR from $7.58$ to $8.20$. For the latter calculation, we obtain an RMSE of $2.06\times10^{-3}$ and a mean signed discrepancy of $-1.38\times10^{-3}$. The corresponding signed errors are shown in~\ref{app:instance-errors}.

We also compute the second-order OTOCs on an NVIDIA RTX 3500 Laptop GPU (12 GB VRAM), without using the INT8 statevector representation. For $q=28$, $H=4$ and $D=16384$, the GPU implementation, including the CPU calculation of the diagonal terms, takes $595$ seconds to compute all $50$ correlators, corresponding to an average of $11.9$ seconds per circuit, with a peak GPU memory allocation of approximately $2$~GiB. This is a factor of $6.1$ faster than our CPU implementation for the same configuration, with essentially the same predictions and an SNR of $7.28$. The root-mean-square difference between the predictions of the two implementations is $2.46\times10^{-5}$, much smaller than their discrepancies with the classical reference. Further details on the numerical implementations are given in the Methods section.

\subsection{Improving the CCS calculation}
\begin{figure}[t]
    \centering
    \includegraphics[width=0.9\linewidth]{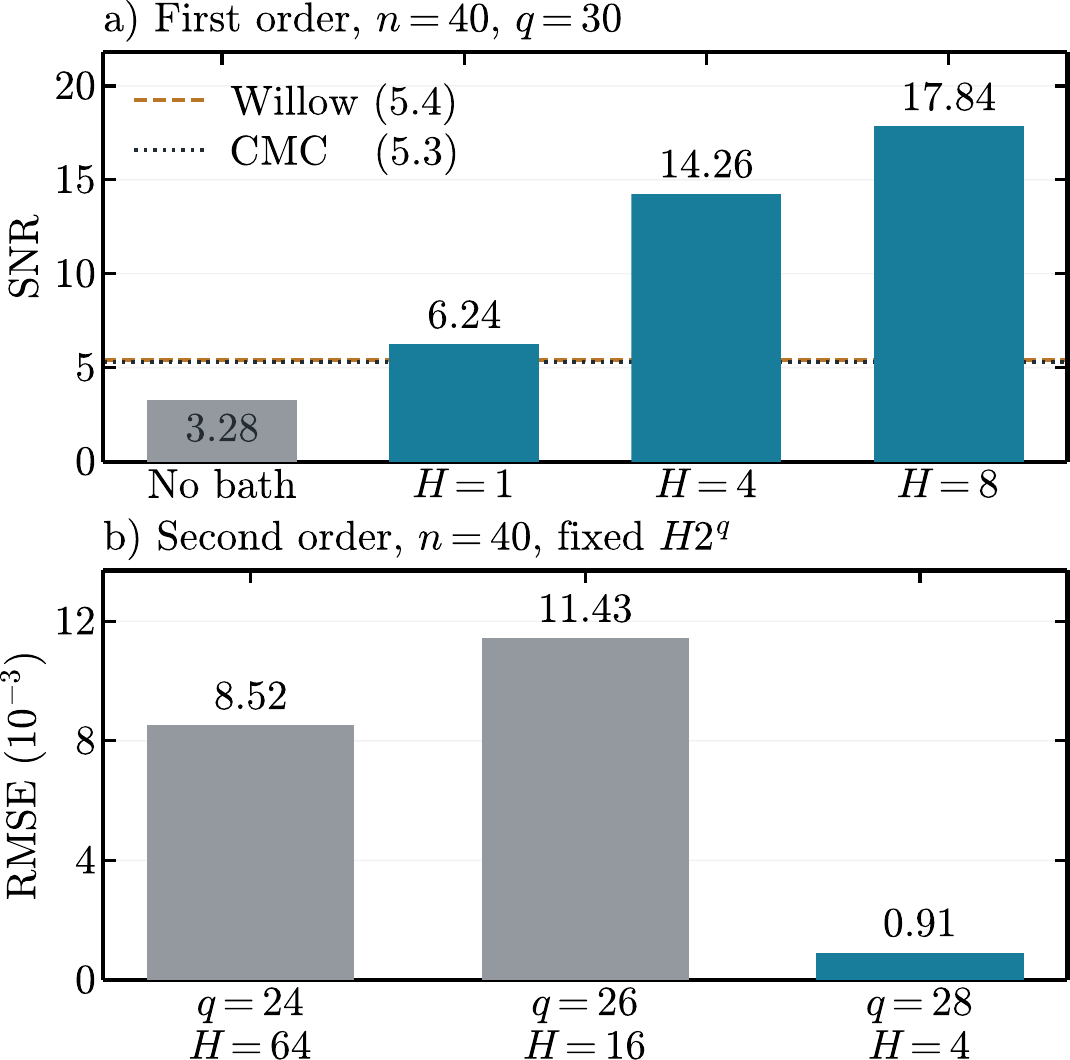}
    \caption{Allocation of computational resources in CCS. (a) Effect of the stochastic environment on the $40$-qubit first-order OTOCs at fixed $q=30$. The decoupled calculation retains all gates within the core but omits the boundary rotations of Eq.~\eqref{eq:conditional-gate}. The horizontal lines indicate the reported Willow and cached Monte Carlo SNRs. (b) RMSE of the off-diagonal second-order OTOCs for ten $40$-qubit circuits and four independently scrambled blocks of bath histories per circuit. The different configurations have the same nominal computational cost $H2^q$. The RMSE is computed over all $40$ predictions, without averaging over the four blocks.}
    \label{fig:resources}
\end{figure}

Two questions arise from the preceding results. First: \textit{To what extent do the qubits outside the coherent core contribute to the OTOC?} Second: \textit{How should we allocate computational resources between the core and its environment?} To address the first question we calculate the $40$-qubit first-order OTOCs using the same $30$-qubit core, but remove the fields exerted by the bath. The resulting SNR is $3.28$, below both Willow and tensor-network Monte Carlo. As shown in Fig.~\ref{fig:resources}(a), accounting for the bath using only one history already increases the SNR to $6.24$, and using eight histories gives $17.84$. The improvement is not simply due to recovering the magnitude of the correlators, as the fitted slope of the predictions against the classical references is already close to one in the absence of the bath.

Next, note that increasing $H$ samples allows us to model the bath more accurately, whereas increasing $q$ changes the approximation itself. To compare these two approaches we calculate the second-order OTOCs of ten of the $40$-qubit circuits with four independent randomizations of the bath histories, taking $(q,H)=(24,64)$, $(26,16)$ and $(28,4)$. These choices have the same nominal cost $H2^q$ in terms of the number of propagated amplitudes. As shown in Fig.~\ref{fig:resources}(b), the $28$-qubit core gives substantially smaller errors than either of the narrower cores. We also find that increasing the bath cluster size and combining calculations on several smaller coherent cores do not consistently improve the predictions for these circuits. Thus, at the computational budgets considered here, there is a benefit to retaining quantum coherence over a sufficiently large set of qubits rather than sampling a more restricted set of coherent dynamics more extensively. 

\subsection{Finite Pauli averaging and the accuracy of the classical references}
\label{sec:finite-pauli}

While the preceding results suggest different avenues for improving the CCS predictions, an important question is whether the accuracy of the classical references allows us to resolve such improvements. This is particularly relevant for the second-order OTOCs, whose reference values, unlike those of their first-order counterparts, are subject to statistical uncertainty. Indeed, for $n=40$ the diagonal contribution entering Eq.~\eqref{eq:off} was estimated using only $20$ Pauli pairs. To understand the implications of this benchmarking protocol, let $\eta_\ell$ denote the error in the reference estimate of the diagonal contribution for circuit $\ell$. We then have
\begin{equation}
    \mathcal C^{(4),{\rm ref}}_{{\rm off},\ell}
    =\mathcal C^{(4)}_{{\rm off},\ell}-\eta_\ell.
    \label{eq:noisy-reference}
\end{equation}
If the reference estimator is unbiased and its Pauli realizations are sampled independently of our calculations, then
\begin{equation}
    \mathbb E_{\rm P}[\RMSE_{\rm ref}^2]
    =\RMSE_{\rm ideal}^2+\overline{\mathbb E_{\rm P}[\eta_\ell^2]},
    \label{eq:reference-mse}
\end{equation}
where $\mathbb E_{\rm P}$ denotes the expectation over the Pauli realizations of the reference. Thus, the statistical uncertainty of the reference can limit the extent to which improvements in the classical simulation are reflected in either the RMSE or the SNR. Furthermore, neither the identities of the Pauli pairs nor whether they were shared between the experimental and classical calculations is specified in the released data by Google. If the same pairs were used, their sampling errors could partially cancel when comparing Willow with the classical reference, whereas CCS estimates the diagonal contribution independently.

To investigate the convergence of CCS in the absence of this uncertainty, we calculate the full second-order OTOCs $\mathcal C^{(4)}$ for two sets of $50$ circuits on $27$ and $31$ qubits, for which we can obtain exact statevector references. We also refer the reader to~\ref{app:history-convergence} for additional details. Retaining all interactions within the six-qubit bath and summing over all bath histories, we obtain RMSEs of $8.4\times10^{-4}$ and $4.5\times10^{-4}$, and SNRs of $24.8$ and $26.1$, respectively. These values are already approached using $H=64$ histories. Furthermore, for $n=27$, retaining quantum coherence at two selected core--bath contacts reduces the RMSE to $2.3\times10^{-4}$ and increases the SNR to $81.0$ without enlarging the core.

In contrast, for the $40$-qubit off-diagonal second-order OTOCs, neither increasing $H$ from four to sixteen at fixed $q=30$ nor increasing $q$ from $29$ to $31$ at fixed $H=4$ leads to a substantial improvement in the agreement with the released reference. While we cannot determine how much of the remaining discrepancy arises from CCS and how much from finite Pauli averaging, our analysis in the SI further illustrates how sensitive the SNR can be to the statistical uncertainty of the reference. This issue becomes particularly relevant for larger and deeper circuits, where resolving increasingly small fluctuations of the off-diagonal correlators may require sampling more Paulis. Interestingly, for the $65$-qubit circuits considered below, we find that increasing the number of Pauli pairs can reduce the agreement with the experimental data, despite reducing the statistical uncertainty in our estimate of the diagonal contribution. This illustrates the difficulty of assessing the convergence of classical simulations when the accuracy of the available reference values is itself uncertain.

\begin{figure*}[t]
    \centering
    \includegraphics[width=0.94\linewidth]{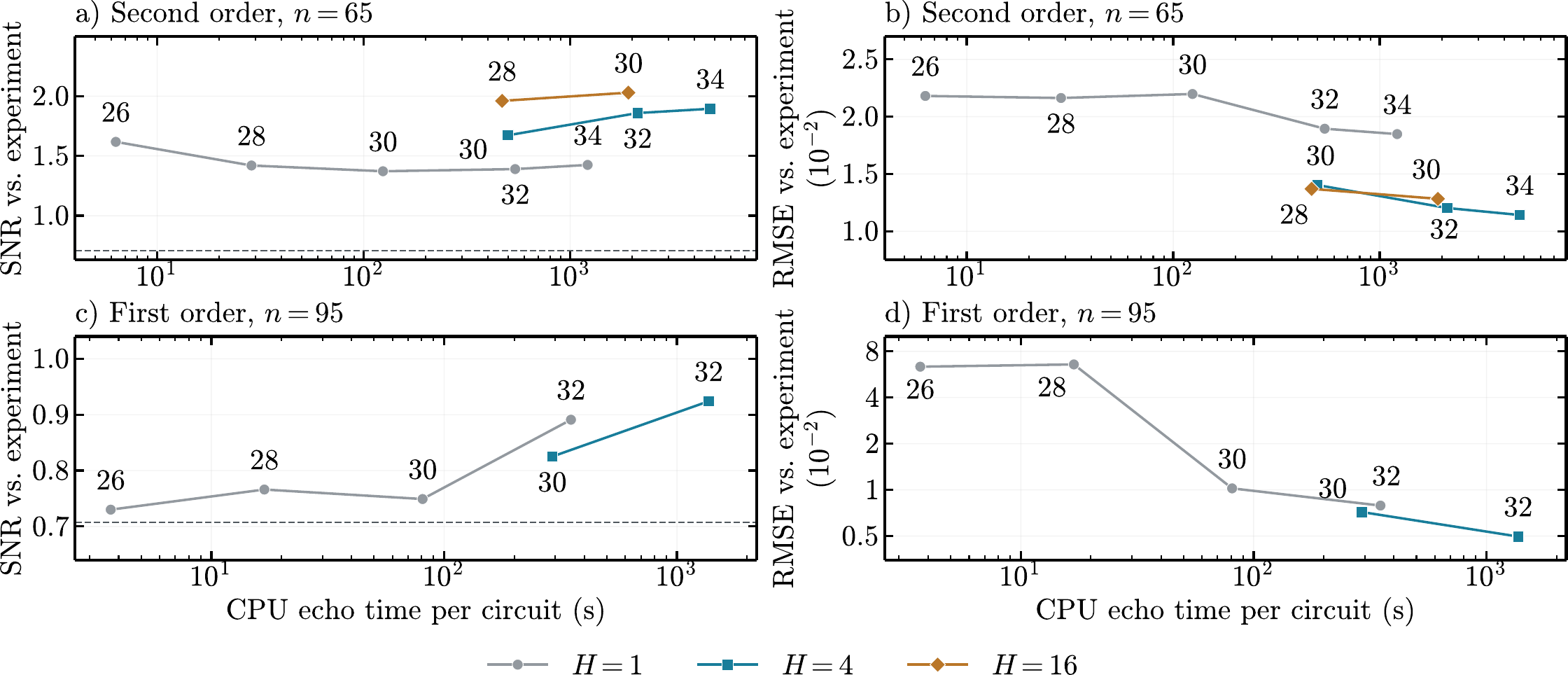}
    \caption{Agreement between CCS and experiment for the original $65$- and $95$-qubit circuits. (a,b) Off-diagonal second-order OTOCs at $n=65$, with $D=4096$ in the Pauli subtraction. (c,d) First-order OTOCs at $n=95$. We report SNR and RMSE against the experimental arrays for all $50$ circuit instances in each configuration. The horizontal axes show median CPU echo propagation time per circuit on four threads, excluding the reusable Pauli subtraction. Labels give the core width $q$ and the marker color denotes the number of histories $H$. The dashed lines in the SNR panels mark zero Pearson correlation. At $n=95$, the reported tensor-network Monte Carlo  SNR against experiment is approximately $0.7$, close to this line.}
    \label{fig:large}
\end{figure*}

\subsection{Classical simulation of larger quantum circuits}
Having established the accuracy of CCS for the $40$-qubit experiments, we now turn to the $65$-qubit second-order OTOCs and the $95$-qubit first-order OTOCs, measured after $23$ and $29$ cycles of the scrambling circuit, respectively. In the absence of classical reference values for the original correlators at these system sizes, we compare our predictions directly with the experimental data.

Let us first consider the off-diagonal second-order OTOCs on $65$ qubits, a regime for which a practical quantum advantage was claimed in Ref.~\cite{google2025observation}. As shown in Fig.~\ref{fig:large}(a,b) and Table~\ref{tab:results}, with a coherent core of only $28$ qubits and $16$ bath histories we obtain an SNR of $1.96$ against the experimental data, using four CPU threads and a median peak memory of $0.84$~GiB. Increasing the core size to $30$ qubits yields an SNR of $2.03$, corresponding to a Pearson correlation of approximately $0.88$. We can further improve the agreement with the experimental fluctuations without increasing the size of the coherent core. To this end, we use calculations with $22$- and $20$-qubit cores as control variates for the stochastic fluctuations of a $24$-qubit core. We further reduce the statistical uncertainty by averaging over both possible outcomes at selected core--bath contacts rather than sampling them individually (see Sec.~\ref{sec:nested-controls}). Together, these two refinements yield an SNR of $2.24$, corresponding to a Pearson correlation of approximately $0.90$. Interestingly, the calculation with a $30$-qubit core still gives a smaller RMSE. Thus, the two calculations differ in the extent to which they reproduce the fluctuations and the magnitude of the experimental correlators. The agreement between the CCS predictions and the experimental data is comparable to the estimated agreement between Willow and the ideal correlators, whose SNR is reported in Ref.~\cite{google2025observation} to be between $2$ and $3$. We note that the Google work uses an SNR above $2$ as a criterion for resolving the OTOC signal. Thus, according to the very same criterion, CCS successfully reproduces the fluctuations of the $65$-qubit off-diagonal second-order OTOCs measured on Willow.

To put these results into perspective, in Ref.~\cite{google2025observation} the estimated time required to obtain the $65$-qubit correlators via exact tensor-network contractions was $3.2$ years on the Frontier supercomputer, compared to an experimental acquisition time of $2.1$ hours on Willow. In contrast, our calculation with $(q,H)=(28,16)$ takes less than ten minutes per circuit on four CPU threads, including the calculation of the diagonal contribution. Thus, rather than seeking to reproduce the full quantum dynamics of the $65$ qubits, retaining quantum coherence within fewer than half of them and accounting for the influence of the remaining qubits through stochastic fields suffices to reproduce much of the information contained in the experimental data.

We next consider the $95$-qubit first-order OTOCs. For these circuits, Ref.~\cite{google2025observation} reports two sets of experiments, one measuring the original correlators and the other averaging over random Pauli insertions throughout the scrambling circuit. For the latter, the authors obtain an SNR of $3.5$ against their classical Monte Carlo simulation and use this value to estimate the accuracy of the original correlators. By exploiting an analytical contraction of the Pauli transfer maps, we obtain an SNR of $11.16$ against our original Monte Carlo reference and $20.62$ against a newer reference with smaller sampling errors (see~\ref{app:diagonal-first-order}). Both SNRs are obtained from the same CCS predictions using $131072$ sampled trajectories per circuit. The difference between them illustrates the influence of the statistical uncertainty of the reference on the SNR. 

The calculation is described in the Methods section and~\ref{app:pauli-first}.
For the original correlators, we find it useful to retain quantum coherence within several smaller subsystems distributed throughout the circuit rather than exclusively within a single coherent core. In particular, we propagate Pauli amplitudes coherently within selected blocks of gates before sampling their transitions, and reduce the statistical uncertainty of the calculation by analytically contracting part of the backward evolution. Combining these calculations, we obtain an SNR of $1.23$ against the experimental data, considerably improving upon the SNR of $0.75$ reported for previous classical simulations (see Sec.~\ref{sec:distributed-blocks}).

To better understand the remaining discrepancy, we explore several refinements of the classical calculation (see~\ref{app:n95-refinements}). We find that the differences between the predictions of our best-performing approximations and the experimental data are highly correlated (with Pearson correlations between $0.992$ and $0.997$), and that combining these predictions does not improve the agreement with experiment. Moreover, neither retaining additional correlations within the bath nor introducing corrections that improve the accuracy of CCS for the $40$-qubit circuits necessarily improves the agreement for the $95$-qubit circuits. These observations suggest that finite stochastic sampling is not the main source of the remaining discrepancy in our best-performing calculations. However, in the absence of classical reference values, we cannot determine to what extent this discrepancy arises from the approximations made in CCS, from inaccuracies in the experimental measurements, or even from other decisions in the Willow data postprocessing (such as the ad hoc error mitigation technique used).

\section{Discussion}

Naively, one could expect that the classical simulation of OTOCs would require accounting for the quantum correlations generated throughout the support of the evolved butterfly operator. Indeed, for the $40$-qubit second-order OTOCs considered here, this support encompasses the entire system, and the states generated during the evolution are difficult to compress~\cite{bermejo2026tensor}. Yet, our results show that neither property precludes an accurate classical calculation of the OTOCs. Rather than attempting to compress the quantum state or truncate the support of the evolved butterfly, CCS seeks to identify the degrees of freedom whose joint quantum dynamics give rise to the fluctuations of the correlator. In this sense, the success of CCS suggests that the quantum correlations relevant to the calculation of higher-order OTOCs can be considerably more amenable to classical simulation than those characterizing the full many-body dynamics.

An interesting avenue opened by our work is the possibility of further improving the classical simulation of OTOCs by exploiting the structure of the correlations between the core and its environment. As shown in the SI,  retaining quantum coherence at two core--bath contacts leads to a substantial improvement in the accuracy of the second-order OTOCs without increasing the size of the coherent core. This illustrates how different approximations within the CCS framework can be combined to systematically account for the quantum correlations relevant to the correlator. Understanding how to best allocate computational resources among these approximations as the system size, circuit depth and order of the OTOC increase remains an open problem.

Beyond their implications for classical simulation, our results raise questions concerning the verification of quantum experiments in regimes where independent reference values are unavailable. In particular, as the classical calculation of a physical quantity becomes more challenging, it may also become more difficult to assess how accurately this quantity is measured on a quantum processor. Even when classical reference values can be obtained by Monte Carlo sampling, their statistical uncertainty  can affect the inferred SNR, as illustrated by our two references for the $95$-qubit Pauli-averaged correlators. Moreover, applying ad hoc techniques to deal with errors, such as a rescaling-based extrapolation assuming an extremely simple global depolarizing noise, can further bias the experimental results and make a match with a simulation potentially not feasible. Then, our results illustrate a further difficulty, as the interference contributions that make the original correlators more challenging to simulate classically are precisely those whose accuracy cannot be independently verified through the Pauli-averaged experiments. Developing verification protocols that are sensitive to these contributions is particularly relevant when assessing claims of quantum computational advantage.

Our results also highlight the distinction between resolving the fluctuations of a correlator, as quantified by the SNR, and accurately reproducing its absolute values. While the former is important for resolving interference contributions, the latter may be particularly relevant for quantitative applications such as Hamiltonian learning, where systematic errors in the correlators can translate into errors in the inferred physical parameters.

Finally, our results motivate a reassessment of the classical computational resources required to simulate quantum scrambling experiments. Indeed, one could keep increasing the resources allocated to CCS to further analyze convergence of SNR and MSRE, but that is beyond the scope of this work. Our main objective was to show that CCS can effectively reproduce the $65$-qubit second-order OTOCs with only a fraction of the computational resources previously estimated to be necessary. More broadly, we envision CCS opening new avenues for the classical simulation of quantum many-body experiments in regimes where conventional simulation techniques have reached their limits. 
\section{Methods}

\subsection{Circuit representation and selection of the core}
\label{app:construction}

The scrambling circuits consist of alternating layers of single-qubit gates and nearest-neighbor two-qubit gates on a two-dimensional lattice. The single-qubit gates are of the form
\begin{equation}
    \mathcal R(\theta,\phi)=e^{-i\frac{\theta}{2}(\cos\phi\,X+\sin\phi\,Y)},
\end{equation}
where $\theta/\pi\in\{1/4,1/2,3/4\}$ and $\phi$ is drawn uniformly from $[-\pi,\pi]$. The two-qubit gates combine an iSWAP with a controlled phase of approximately $0.35$ rad, and their locations follow a prescribed pattern. We use the released circuit matrices, including the phases of the individual gates, in constructing the simulations~\cite{GoogleEchoesData}.

Consider a two-qubit gate $u_t=w_te^{-ih_t}$ acting on physical sites $\ell,\ell'$. Since $h_t$ is diagonal in the computational basis, we can expand it as
\begin{equation}
    h_t=\alpha_t\id+\beta_t Z_\ell+
    \gamma_t Z_{\ell'}+g_t Z_\ell Z_{\ell'}.
    \label{eq:diagonal}
\end{equation}
The coefficients are obtained directly from the phases of the diagonal entries of $w_t^\dagger u_t$. Since all four terms in Eq.~\eqref{eq:diagonal} commute, we can discard the global phase and treat the terms proportional to $\beta_t$ and $\gamma_t$ as single-qubit rotations. This leaves the interaction $e^{-ig_t Z_aZ_b}$ in the moving reference frame, with $a$ and $b$ defined as in the main text.

\subsection{Sampling the stochastic environment}
\label{app:sampling}

Each bath cluster is initialized in its all-zero state and evolved coherently between contacts. At a core--bath contact, the outcome $s$ associated with the projection of the bath qubit $b$ is sampled according to its Born probability
\begin{equation}
    p_s=\bra{\psi}P_b^s\ket{\psi},
\end{equation}
where $\ket{\psi}$ is the current state of the cluster. The cluster state is then updated as
\begin{equation}
    \ket{\psi}\longmapsto
    \frac{P_b^s\ket{\psi}}{\sqrt{p_s}},
\end{equation}
and the corresponding rotation $e^{-ig_tsZ_a}$ is applied to the core. At a contact between two bath clusters, both interacting qubits are projected. Conditioned on their outcomes, the $ZZ$ interaction contributes only a scalar phase and can be omitted. In this way, the clusters are evolved independently and the sampling probabilities are determined solely by their internal dynamics and previous projection outcomes.

Rather than introducing a different uniform random variable for each projection, we encode the entire sequence of outcomes of a cluster in a single uniform coordinate $r\in[0,1)$. For a projection with probability $p_+$ of obtaining $s=+1$, the outcome and the coordinate used for the next projection are given by
\begin{equation}
    (s,r')=\begin{cases}
        (+1,r/p_+), & r<p_+,\\
        (-1,(r-p_+)/(1-p_+)), & r\geq p_+.
    \end{cases}
    \label{eq:sobol-recycle}
\end{equation}
Only branches of nonzero probability are sampled. Conditioned on either outcome, $r'$ is again uniformly distributed on $[0,1)$. Thus, this procedure generates the joint Born distribution of the sequence of projections within the cluster, while reducing the dimension of the sampling problem from the total number of projections to the number of bath clusters.

We generate the initial coordinates of the clusters using scrambled Sobol sequences~\cite{sobol1967distribution}. Each point in the sequence determines a history $\boldsymbol{s}$, and hence a conditional unitary $V_{C,\boldsymbol{s}}$. The same unitary and its adjoint are used in every occurrence of the forward and backward evolutions entering Eq.~\eqref{eq:estimator}.

\subsection{Reducing fluctuations using nested coherent cores}
\label{sec:nested-controls}

For the $65$-qubit second-order OTOCs, we introduce two refinements to reduce the statistical uncertainty in Eq.~\eqref{eq:estimator}. In these calculations, we describe the bath of the $24$-qubit core using a matrix product state with maximum bond dimension $32$, allowing us to retain correlations between bath qubits beyond the independent-cluster approximation. We sample successive projections according to their conditional Born probabilities using scrambled Sobol coordinates indexed by the gates of the transformed circuit.

First, we explicitly average over the two possible outcomes of a selected core-bath projection. Let $R_{q,h}$ denote the full second-order correlator for the $h$-th history of a core of size $q$. For each of the four histories of the $24$-qubit calculation, we perform an additional calculation with the opposite outcome at the selected projection, obtaining
\begin{equation}
    Z_h=(1-p_h)R_{24,h}+p_h R_{24,h}^{\rm opp},
    \label{eq:conditional-integration}
\end{equation}
where $p_h$ is the conditional Born probability of the opposite outcome. We use the same random numbers to sample subsequent projections in both calculations. This averaging preserves the expectation of the stochastic model provided that the projection is selected independently of its outcome.

Second, we exploit the correlations between the fluctuations of calculations with different core sizes. Since calculations with smaller cores are computationally cheaper, we can sample more histories and use them to reduce the fluctuations of the larger-core estimate. We obtain cores of $22$ and $20$ qubits by treating additional qubits of the $24$-qubit core as part of the bath, and construct
\begin{align}
    \widehat R_{24}={}&\overline Z^{(4)}
    +\beta_{22}(\overline R_{22}^{(32)}-\overline R_{22}^{(4)})
    \nonumber\\
    &+\beta_{20}(\overline R_{20}^{(16)}-\overline R_{20}^{(4)}),
    \label{eq:nested-controls}
\end{align}
where the superscripts denote the number of histories included in each average. By sharing the outer bath histories, the differences in Eq.~\eqref{eq:nested-controls} are correlated with the fluctuations of the $24$-qubit estimate while having zero expectation.

Writing $Y=\overline Z^{(4)}$ and $\bm X=(\overline R_{22}^{(4)}-\overline R_{22}^{(32)},\overline R_{20}^{(4)}-\overline R_{20}^{(16)})^{\mathsf T}$, the coefficients minimizing the variance satisfy
\begin{equation}
    \operatorname{Cov}(\bm X,\bm X)\bm\beta
    =\operatorname{Cov}(\bm X,Y).
    \label{eq:control-covariance}
\end{equation}
For each circuit, we estimate the covariances from the fluctuations across bath histories of the remaining $49$ circuits, without using experimental data. Finally, we subtract the diagonal contribution estimated with $D=4096$. Further details and numerical results are given in~\ref{app:n65-controls}.

\subsection{Calculation of Pauli-averaged OTOCs}
\label{app:pauli}

Let us begin by discussing the calculation of the diagonal contribution to the second-order OTOCs. Let $t_*$ denote the Pauli insertion cut in the scrambling circuit. We write $U_T=U_sU_p$, where
\begin{equation}
    U_p=u_{t_*}\cdots u_1,\qquad
    U_s=u_T\cdots u_{t_*+1}.
\end{equation}
For a Pauli string $P$ inserted at this cut, we define
\begin{equation}
    B_P(T)=U_p^\dagger P U_s^\dagger B U_s P U_p.
\end{equation}
The diagonal contribution to the second-order OTOC is then given by
\begin{multline}
    \Cdiag=\mathbb E_{P,P'}\!\left[
    \bra{0_n}B_P(T)M B_{P'}(T)M\right.\\
    \left.\vphantom{\bra{0_n}}
    B_{P'}(T)M B_P(T)\ket{0_n}\right],
    \label{eq:diag-twirl}
\end{multline}
where $P$ and $P'$ are independently and uniformly sampled from the set of $n$-qubit Pauli strings.

Rather than evaluating Eq.~\eqref{eq:diag-twirl} directly, we exploit the structure of the Pauli-averaged correlator. To this end, we expand the evolved butterfly at the insertion cut in the unnormalized Pauli basis, leading to 
\begin{equation}
    U_s^\dagger B U_s=\sum_R a_R R,
    \qquad a_R=2^{-n}\Tr[R U_s^\dagger B U_s],
\end{equation}
where the coefficients $a_R$ are real and satisfy $\sum_R a_R^2=1$. Conjugating a Pauli string $R$ by $P$ gives $PRP=\chi_P(R)R$, where $\chi_P(R)$ is $+1$ if the operators commute and $-1$ otherwise. Since
\begin{equation}
    \mathbb E_P[\chi_P(R)\chi_P(R')]=\delta_{R,R'},
\end{equation}
applying this identity twice in Eq.~\eqref{eq:diag-twirl} gives
\begin{align}
    \Cdiag={}&\sum_{R,R'}a_R^2a_{R'}^2\,f(R,R'),
    \nonumber\\
    f(R,R')={}&
    \bra{0_n}B_R M B_{R'} M B_{R'} M B_R\ket{0_n},
    \label{eq:diag}
\end{align}
where $B_R=U_p^\dagger R U_p$. Hence, the diagonal contribution can be obtained by independently sampling two Pauli strings from the distribution $p_R=a_R^2$ and evaluating $f(R,R')$.

To approximate the Pauli distribution at the insertion cut, we propagate coherent blocks of at most four qubits, from which we generate a pool of $2048$ Pauli strings. We then sample $D$ pairs of Pauli strings with replacement from this pool. To calculate $f(R,R')$, it suffices to propagate the closed component of the prefix circuit containing the probe, as the contributions from the remaining components cancel. Furthermore, for pairs sharing the first Pauli string we reuse the corresponding intermediate state, and repeated pairs are evaluated only once, accounting for their multiplicities.

We use $D=4096$ Pauli pairs for the original second-order OTOC parameter sweeps and also consider $D=16384$ for the $40$-qubit benchmark. Since the diagonal contribution depends on the circuit and the insertion cut, but not on the coherent core used to calculate $\mathcal C^{(4)}$, it can be reused across calculations with different values of $q$ and $H$. Increasing $D$ reduces the sampling error associated with the empirical Pauli distribution, whereas improving the approximation to this distribution requires refining the description of the operator dynamics.

For the Pauli-averaged first-order OTOCs, averaging over independent Pauli insertions between successive gates maps the evolution of the squared Pauli coefficients onto a classical stochastic process. Rather than sampling the entire evolution, we calculate the influence of a subset of the gates on the final measurement by propagating the corresponding function of the Pauli labels backwards under the transfer maps. Evaluating this function on sampled trajectories at an intermediate cut amounts to calculating the conditional expectation of the remaining evolution and thus reduces the statistical uncertainty of the calculation. By reordering the transfer maps whenever this leaves their product unchanged, we can increase the number of gates treated analytically without increasing the support of the contraction. For the $95$-qubit circuits, we contract $72$ gates analytically with a maximum support of $12$ qubits and sample $131072$ Pauli trajectories per circuit. The derivation and the comparison with the calculation without reordering are given in~\ref{app:pauli-first}.

\subsection{Distributed coherent blocks for first-order OTOCs}
\label{sec:distributed-blocks}

For the original first-order OTOCs, different Pauli components
of the evolved butterfly can interfere, and the evolution of
the squared Pauli coefficients alone does not determine the
correlator. Rather than retaining quantum coherence within
a single subsystem, we therefore distribute coherence among
small blocks of gates throughout the transformed circuit.

We group gates into blocks acting on at most three qubits
and propagate Pauli amplitudes coherently within each block.
For a block comprising $m$ gates with Pauli transfer matrices
$T_1,\ldots,T_m$, we sample transitions according to
\begin{equation}
    K(R',R)=\left|(T_m\cdots T_1)(R',R)\right|^2.
    \label{eq:coherent-block-kernel}
\end{equation}
This retains interference between Pauli paths within each
block, while neglecting interference across block boundaries.
We additionally retain coherence within a terminal component
of up to ten qubits containing the probe, whose response
to all incoming Pauli strings is obtained using a
symplectic Walsh--Hadamard transform.

To reduce sampling fluctuations, we propagate this response
backwards through the block transition kernels, analytically
contracting the evolution up to a maximum width of twelve
qubits. We then sample only the remaining part of the circuit.
This contraction reduces statistical uncertainty without
introducing further approximations. For the $95$-qubit
circuits, we sample $786432$ trajectories per circuit and
combine the resulting estimate with an independently
calculated Walsh-dual estimate, assigning equal weights
without fitting to the experimental data.

\subsection{Numerical implementations and computational resources}
\label{app:implementation}

In a statevector representation of the coherent core, applying a local gate requires $O(2^q)$ operations. Denoting by $L_C$ the number of gates in the conditional forward circuit, the cost of calculating an OTOC of order $k$ using $H$ histories scales as $O(kHL_C2^q)$. This count excludes the construction of the coherent core, the generation of the histories and the calculation of the diagonal contribution to the second-order OTOCs. Since the histories can be processed sequentially, the storage requirement for the core statevector is $O(2^q)$, independent of $H$. Similarly, denoting by $n_{\rm cl}$ the maximum number of qubits in a bath cluster, the propagation of a cluster requires $O(2^{n_{\rm cl}})$ storage and work per local gate. Thus, for fixed $n_{\rm cl}$, the total memory required to represent the bath clusters grows at most linearly with $n-q$.

For the CPU calculations we store the core statevector in blocks of $32$ complex amplitudes. The real and imaginary components of each block are represented by signed eight-bit integers and a common FP32 scale
\begin{equation}
    \lambda_\nu=\frac{1}{127}\max_{x\in\nu}|x|,
\end{equation}
where $\nu$ labels the block and $x$ runs over its real and imaginary components. The components are divided by $\lambda_\nu$ and rounded to the nearest signed integer. Blocks whose amplitudes are all zero are stored as zeros. This representation requires $2.125\times2^q$ bytes for the core statevector.

To put the memory requirements into perspective, a full $40$-qubit complex64 statevector requires $8$~TiB of storage, whereas a $29$-qubit complex64 statevector requires $4$~GiB. The blockwise INT8 representation further reduces this requirement to approximately $1.06$~GiB. Thus, the reduction in statevector storage by a factor of $2048$ arising from the choice of coherent core is complemented by a further factor of approximately $3.76$ arising from the numerical representation of the state. Including workspace, the median peak resident memory of our $29$-qubit core calculations is $1.33$~GiB.

In the CPU implementation, the statevector is unpacked into FP32 tiles, groups of up to $24$ gates involving at most five high-index bits are applied, and the resulting amplitudes are stored back in the blockwise INT8 representation. Expectation values are accumulated in FP64 without rescaling by the final squared norm. To assess the effect of quantizing the statevector, we compare calculations of a first-order OTOC for a fixed $24$-qubit core and a fixed history using different numerical representations. Relative to complex64 propagation, the changes in the calculated correlator are $4.0\times10^{-6}$ and $2.2\times10^{-8}$ for INT8 and INT12 storage, respectively.

We also implement the simulation on an NVIDIA RTX 3500 Laptop GPU with $12$~GB of device memory, using FP32 complex amplitudes and FP64 accumulation of the correlators. Rather than reading and writing the entire statevector for each elementary gate, we load tiles of the statevector into shared memory, apply a sequence of gates in their original order, and write the resulting amplitudes back to device memory. In $48$ small-state comparisons this implementation reproduced the states obtained by applying the gates individually in FP32 bit for bit. In independent comparisons with complex128 calculations at $q=12$, the largest difference in the calculated correlators was $5.21\times10^{-8}$.

Table~\ref{tab:backends} compares the CPU and GPU implementations for all $50$ circuits of the $40$-qubit off-diagonal second-order OTOC benchmark at $q=28$, $H=4$ and $D=16384$. In both implementations the diagonal contributions are calculated on the CPU. The GPU calculation requires $595$~s, compared to $3626.7$~s for the CPU calculation. The peak device memory allocation is approximately $2$~GiB. The corresponding process-based upper estimates of the peak host memory are $6.22$~GiB for the CPU implementation and $2.01$~GiB for the GPU implementation.

The reported runtimes are measured from the start to the completion of the corresponding calculation, including the calculation of the diagonal contribution. The GPU runtime including the initialization and finalization of the controller is $612.5$~s.

\begin{table}[t]
    \centering
    \small
    \setlength{\tabcolsep}{4pt}
    \begin{tabular}{lrr}
        \toprule
        & CPU & GPU + CPU \\
        \midrule
        Full OTOCs (s) & 3501.3 & 453.8 \\
        Diagonal contributions (s) & 118.0 & 122.0 \\
        Calculation of metrics (s) & 2.3 & 7.1 \\
        Total worker time (s) & 3626.7 & 595.0 \\
        \midrule
        SNR & 7.275 & 7.281 \\
        RMSE ($10^{-3}$) & 2.250 & 2.240 \\
        Mean signed error ($10^{-3}$) & $-1.380$ & $-1.373$ \\
        \bottomrule
    \end{tabular}
    \caption{Comparison of the CPU and GPU implementations for the $50$ off-diagonal second-order OTOCs at $n=40$, $q=28$, $H=4$ and $D=16384$. The CPU and GPU implementations use INT8 and FP32 statevector storage, respectively. In both cases the diagonal contributions are calculated on the CPU. The total worker time includes additional computational overhead.}
    \label{tab:backends}
\end{table}

For the CV calculation in Table~\ref{tab:results}, the estimated propagation time of $151$~s per circuit is obtained by combining the estimated cost of the $52$ ordinary histories ($121$~s) with that of four additional conditional branches (approximately $7.47$~s each). The $0.29$~GiB memory requirement is based on the peak resident memory of the individual propagation kernels. These are component-based estimates and do not include the diagonal subtraction or establish the end-to-end resource requirements of the CV calculation. For the distributed coherent-block calculation, the three runs have a combined median propagation time of $35.47$~s per circuit on four workers with single-threaded numerical libraries. A reproduction of the three runs for one circuit gives a maximum process memory of $721$~MiB. These resource figures exclude the separately calculated Walsh-dual contribution.

\subsection{Benchmarks and reference data}
\label{app:metrics}

Each of the benchmarks considered in this work consists of $50$ circuit realizations. For the $40$-qubit first-order OTOCs we use the released exact classical reference values, whereas for the off-diagonal second-order OTOCs we use the released classical values obtained with finite Pauli averaging. For the original $65$- and $95$-qubit correlators we use the experimental data. For the Pauli-averaged $95$-qubit first-order OTOCs we compare the same CCS predictions with two classical Monte Carlo reference vectors, obtained using $524288$ and $262144$ trajectories per circuit, respectively. Despite its smaller sample count, the latter reference has lower reported statistical uncertainty (see~\ref{app:diagonal-first-order}). The experimental SNR of $3.5$ is taken from the comparison with the Monte Carlo simulation in Ref.~\cite{google2025observation}, rather than recalculated against either of our reference vectors.

To quantify the agreement between the CCS predictions and the reference values, we calculate the SNR according to Eq.~\eqref{eq:snr}, standardizing each array of correlators separately. For a set of $m$ correlators, we also calculate the RMSE and the mean signed discrepancy,
\begin{align}
    \RMSE&=\sqrt{\frac{1}{m}\sum_{\ell=1}^m
    (\mathcal C_{{\rm CCS},\ell}-
    \mathcal C_{{\rm ref},\ell})^2},\\
    \overline{\Delta\mathcal C}
    &=\frac{1}{m}\sum_{\ell=1}^m
    (\mathcal C_{{\rm CCS},\ell}-
    \mathcal C_{{\rm ref},\ell}).
\end{align}
Here $\mathcal C$ denotes the correlator of interest. Unlike the SNR, these metrics are sensitive to differences in the mean values and magnitudes of the correlators.

The Willow data for the $40$-qubit circuits shown in Fig.~\ref{fig:results} and~\ref{app:instance-errors} are extracted from the vector graphics in Figs.~3e and S8a of Ref.~\cite{google2025observation}. In particular, for the off-diagonal second-order OTOCs we use the reported error-mitigated data. The SNRs for Willow and the classical simulation methods of Ref.~\cite{google2025observation} are taken directly from that work rather than calculated from the digitized values. The metrics for CCS are calculated from the numerical predictions and the corresponding reference data.

\subsection{Refinements of the core and bath}
\label{app:refinements}

\begin{table}[t]
    \centering
    \begin{tabular}{lrrr}
        \toprule
        Method & $H$ & SNR & RMSE ($10^{-4}$) \\
        \midrule
        Decoupled core & -- & 3.28 & 6.29 \\
        CCS & 1 & 6.24 & 3.03 \\
        CCS & 4 & 14.26 & 1.45 \\
        CCS & 8 & 17.84 & 1.17 \\
        \bottomrule
    \end{tabular}
    \caption{Effect of coupling the coherent core to its environment for the $50$ first-order OTOCs at $n=40$ and $q=30$.}
    \label{tab:bath-ablation}
\end{table}

To assess the importance of coupling the coherent core to
its environment, we compare calculations with a fixed
$30$-qubit core for the $40$-qubit first-order OTOCs, with
and without the rotations arising from core-bath interactions.
As shown in Table~\ref{tab:bath-ablation}, accounting for
the bath increases the SNR from $3.28$ to $6.24$ with a
single history, and to $17.84$ with eight histories.

We also investigate the allocation of computational resources
between the core and bath at fixed $H2^q$. For the $40$-qubit
second-order OTOCs, increasing the core size while reducing
the number of histories leads to more accurate predictions
Fig.~\ref{fig:resources}(b). Alternative core selection
procedures, including angle-dependent influence weights and
averaging over different cores, do not improve upon our
original construction.

Following Ref.~\cite{bermejo2026coherent}, we further explore
whether quantum correlations between the core and different
bath regions can be accounted for separately. At comparable
computational cost, including both regions in the same
coherent core yields a considerably smaller error than
combining their individual contributions ($0.000914$
compared with $0.01146$). Increasing the size of the bath
clusters at fixed core size likewise does not yield
consistent improvements. These results support allocating
computational resources preferentially to the coherent core
for the benchmarks considered here.

\section*{Acknowledgments}
The authors thank Lukasz Cincio for his assistance with the deployment of the numerical simulations. MC. acknowledges support by the Laboratory Directed Research and Development (LDRD) program of Los Alamos National Laboratory (LANL) under project number 20260043DR. This work was also supported by the Quantum Science Center (QSC), a National Quantum Information Science Research Center of the U.S. Department of Energy (DOE). PB. acknowledges support from DIPC. 
\section*{Data availability}
The circuits and reference data for the OTOC benchmarks are available through the data release accompanying Ref.~\cite{google2025observation,GoogleEchoesData}.

\section*{Code availability}
Code can be made available upon reasonable request.

\bibliography{quantum}
\clearpage
\onecolumngrid

\begin{center}
    {\Large\bfseries Supplementary Information}\\[0.5em]
    {\large\bfseries Coherent-core simulation of out-of-time-order correlators}
\end{center}

\vspace{1em}

\setcounter{section}{0}
\setcounter{subsection}{0}
\renewcommand{\thesection}{S\arabic{section}}
\renewcommand{\thesubsection}{\thesection.\arabic{subsection}}

\setcounter{equation}{0}
\numberwithin{equation}{section}

\setcounter{figure}{0}
\renewcommand{\thefigure}{S\arabic{figure}}

\setcounter{table}{0}
\renewcommand{\thetable}{S\arabic{table}}

\ifdefined\theHsection
    \renewcommand{\theHsection}{SI.\arabic{section}}
    \renewcommand{\theHfigure}{SI.\arabic{figure}}
    \renewcommand{\theHtable}{SI.\arabic{table}}
\fi

\section{Fluctuations of OTOCs across circuit realizations}
\label{app:otoc-fluctuations}

The average behavior of OTOCs in random quantum circuits does not in general determine their values for individual circuit realizations. Indeed, the ensemble-averaged squared Pauli coefficients of an evolved operator can often be described by a classical stochastic process~\cite{nahum2018operator,von2018operator}. In the circuits considered here, however, different realizations share the same arrangement of two-qubit gates and the same probe and butterfly operators, but differ in the parameters of the single-qubit rotations. The value of the OTOC thus depends on the microscopic details of the dynamics.

To understand the origin of these fluctuations, let us consider the Pauli expansion of the butterfly at the insertion cut, $U_s^\dagger B U_s=\sum_R a_R R$, where the coefficients $a_R$ are defined in the Methods. Different paths in Pauli space can contribute to the same coefficient $a_R$, and their amplitudes interfere. Furthermore, defining $B_R=U_p^\dagger R U_p$, we can write the full second-order OTOC as
\begin{align}
    \mathcal C^{(4)}={}&\sum_{R_1,R_2,R_3,R_4}
    a_{R_1}a_{R_2}a_{R_3}a_{R_4}
    \mathcal F(R_1,R_2,R_3,R_4),\nonumber\\
    \mathcal F(R_1,R_2,R_3,R_4)={}&
    \bra{0_n}B_{R_1}M B_{R_2}M B_{R_3}M B_{R_4}M\ket{0_n}.
    \label{eq:otoc2-cut-expansion}
\end{align}
As follows from Eq.~\eqref{eq:diag-twirl}, the Pauli averaging retains only the terms for which $R_1=R_4$ and $R_2=R_3$. Hence,
\begin{equation}
    \Coff=\sum_{R_1,R_2,R_3,R_4}
    a_{R_1}a_{R_2}a_{R_3}a_{R_4}(1-\delta_{R_1,R_4}\delta_{R_2,R_3})
    \mathcal F(R_1,R_2,R_3,R_4).
    \label{eq:otoc2-interference}
\end{equation}
Thus, in addition to the interference occurring during the evolution of the butterfly, the off-diagonal second-order OTOC probes interference between different components of the evolved operator. The latter cannot in general be recovered from the squared Pauli coefficients at the insertion cut alone. In Ref.~\cite{google2025observation}, the fluctuations of first- and second-order OTOCs across circuit realizations were observed to decay algebraically with evolution time when the butterfly is displaced so as to remain near the front of the spreading operator.

\section{Convergence and refinements of CCS}
\label{app:history-convergence}

\subsection{Convergence with the number of bath histories}

To study the convergence of CCS independently of the uncertainty introduced by finite Pauli averaging, we consider the full second-order OTOCs $\mathcal C^{(4)}$ of two sets of $50$ circuits, with $n=27$ and $31$ qubits and $17$ and $18$ cycles of the scrambling circuit, respectively. We obtain the reference values using complex128 statevector propagation.

We take $(n,q)=(27,21)$ and $(31,25)$, such that in both cases the bath consists of six qubits and there are eight core--bath contacts in the forward circuit. Here we treat the entire bath as a single cluster and retain all interactions among bath qubits. The coupling to the core is described by stochastic fields as in the main text.

Since there are only $2^8=256$ possible bath histories, we can calculate the history average without sampling,
\begin{equation}
    \mathcal C^{(4)}_C=\sum_{\boldsymbol{s}}p(\boldsymbol{s})
    \bra{0_C}[B_{\boldsymbol{s}}(T)M]^4\ket{0_C},
    \label{eq:exact-history-mean}
\end{equation}
where $p(\boldsymbol{s})=\prod_{j=1}^{8}p(s_j|s_1,\ldots,s_{j-1})$ and the conditional probabilities are calculated as in Sec.~\ref{app:sampling}. Comparing this average with the exact statevector reference isolates the error associated with the description of the bath, while comparing it with Eq.~\eqref{eq:estimator} isolates the error associated with sampling its histories.

For each value of $H$ we compute the correlators using eight independently scrambled Sobol sequences. We calculate the RMSE and SNR separately for each sequence over the $50$ circuits.

\begin{figure}[htbp]
    \centering
    \includegraphics[width=0.92\linewidth]{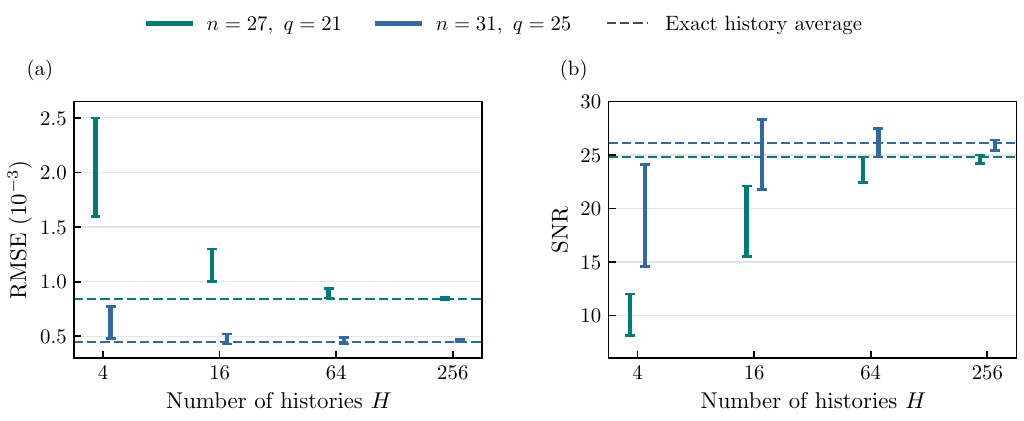}
    \caption{Convergence of CCS for the full second-order OTOCs in the absence of finite-Pauli uncertainty. (a) RMSE and (b) SNR with respect to the exact statevector reference values for $50$ circuits at each system size. We use $(n,q)=(27,21)$ and $(31,25)$, treating the entire six-qubit bath as a single cluster. The vertical segments indicate the minimum and maximum of the metrics obtained for eight independently scrambled Sobol sequences at each $H$. The horizontal dashed lines give the results obtained by calculating Eq.~\eqref{eq:exact-history-mean} over all $256$ histories with their respective probabilities.}
    \label{fig:history-convergence}
\end{figure}

As shown in Fig.~\ref{fig:history-convergence}, for $n=27$, increasing $H$ from four to sixty-four reduces the RMSE from $(1.60\text{--}2.50)\times10^{-3}$ to $(0.85\text{--}0.94)\times10^{-3}$ and increases the SNR from $8.1$--$12.0$ to $22.4$--$24.8$. For $n=31$, the corresponding RMSEs are $(0.48\text{--}0.77)\times10^{-3}$ and $(0.43\text{--}0.49)\times10^{-3}$, with SNRs of $14.6$--$24.1$ and $24.8$--$27.5$. The probability-weighted averages in Eq.~\eqref{eq:exact-history-mean} yield RMSEs of $8.4\times10^{-4}$ and $4.5\times10^{-4}$ and SNRs of $24.8$ and $26.1$, respectively. Thus, using $H=64$ histories already approaches the accuracy obtained by summing over all $256$ histories. We next investigate how to further improve these results at fixed core size.

\subsection{Retaining coherence at selected core--bath contacts}
\label{app:boundary-rank}

Rather than describing every core--bath interaction by a stochastic field, we can retain quantum coherence at selected contacts. To this end, let $\mathcal J\subset\partial C$ denote the set of $L=|\mathcal J|$ selected contacts in the forward circuit and let $d_E$ be the dimension of the bath space retained coherently. In an interaction picture for the bath, we represent the state for a given history as
\begin{equation}
    \ket{\widetilde\Psi_{\boldsymbol{s}}(t)}
    =\sum_{\alpha=1}^{d_E}
    \ket{\psi_{\boldsymbol{s},\alpha}(t)}_C
    \otimes S_{\boldsymbol{s}}\ket{\alpha},
    \label{eq:boundary-state}
\end{equation}
where $S_{\boldsymbol{s}}$ is an isometry into the bath Hilbert space whose range contains $\ket{0_E}$. Let $F_{\boldsymbol{s}}(t)$ denote the history-dependent bath frame. At a selected contact $j$, the bath operator in this frame is
\begin{equation}
    A_{j,\boldsymbol{s}}=F_{\boldsymbol{s}}^\dagger(t_j)
    Z_{b_j}F_{\boldsymbol{s}}(t_j).
\end{equation}
We construct the retained bath space by applying the selected operators $A_{j,\boldsymbol{s}}$ to $\ket{0_E}$ and, when needed, repeatedly applying them to the resulting directions. The corresponding core--bath interaction is approximated by the unitary
\begin{equation}
    \exp\left[-ig_j Z_{a_j}\otimes
    (S_{\boldsymbol{s}}^\dagger A_{j,\boldsymbol{s}}
    S_{\boldsymbol{s}})\right].
    \label{eq:boundary-gate}
\end{equation}
This amounts to compressing the generator of the interaction to the retained bath space, with the local phases treated as in the diagonal gate decomposition.

At contacts outside $\mathcal J$, we sample the fields using the reference bath state $\ket{v}=F_{\boldsymbol{s}}(t_j)\ket{0_E}$, as in the stochastic calculation. To preserve a unitary conditional evolution on the retained space, we implement the update of the reference bath state by a Householder reflection. For the sampled outcome $s$ with nonzero probability, let $p_s=\bra{v}P_{b_j}^s\ket{v}$ and $\ket{w}=P_{b_j}^s\ket{v}/\sqrt{p_s}$. The unitary
\begin{equation}
    W=\id-2\frac{\ket{d}\bra{d}}{\braket{d|d}},\qquad\ket{d}=\ket{v}-\ket{w}
\end{equation}
maps $\ket{v}$ to $\ket{w}$, with $W=\id$ when the states coincide. We update the bath frame by $F_{\boldsymbol{s}}\mapsto WF_{\boldsymbol{s}}$ and apply the corresponding conditional rotation to the core. Only contacts outside $\mathcal J$ are projected in constructing the bath frame. The reflection implements the update on the reference bath state, while the coupling at these contacts is still represented by stochastic fields. As in Eq.~\eqref{eq:estimator}, the same conditional evolution and its adjoint are used throughout the calculation of the OTOC. For the circuits considered here, there are at most $2^{8-L}$ histories, which we either sample using Sobol sequences or sum with their respective probabilities.

We compare two prescriptions for selecting the contacts. The first (causal) ranks them according to their entangling angles and relevance to the propagation of information between the probe and butterfly. The second (connected) also accounts for correlations between the bath operators at different contacts. Let $F_0(t)$ be the bath frame in the absence of the core and of the conditional projections, $A_j^{(0)}=F_0^\dagger(t_j)Z_{b_j}F_0(t_j)$, and $\delta A_j^{(0)}=A_j^{(0)}-\bra{0_E}A_j^{(0)}\ket{0_E}$. For two contacts $j,j'$, we define the score
\begin{equation}
    \omega_{jj'}=\zeta_j\zeta_{j'}
    \left|\bra{0_E}\delta A_j^{(0)}\delta A_{j'}^{(0)}\ket{0_E}\right|,
    \label{eq:boundary-pair-score}
\end{equation}
where $\zeta_j=|\sin g_j|\sqrt{0.05+0.95\,c_j/c_{\max}}$, $c_j$ is the nonnegative causal score of contact $j$ and $c_{\max}=\max_j c_j$ (taken to be one if all scores vanish). For $L=2$ we retain the pair with the largest score among the $28$ possible pairs. Neither prescription requires knowledge of the exact correlators.

\begin{figure*}[t]
    \centering
    \includegraphics[width=0.93\linewidth]{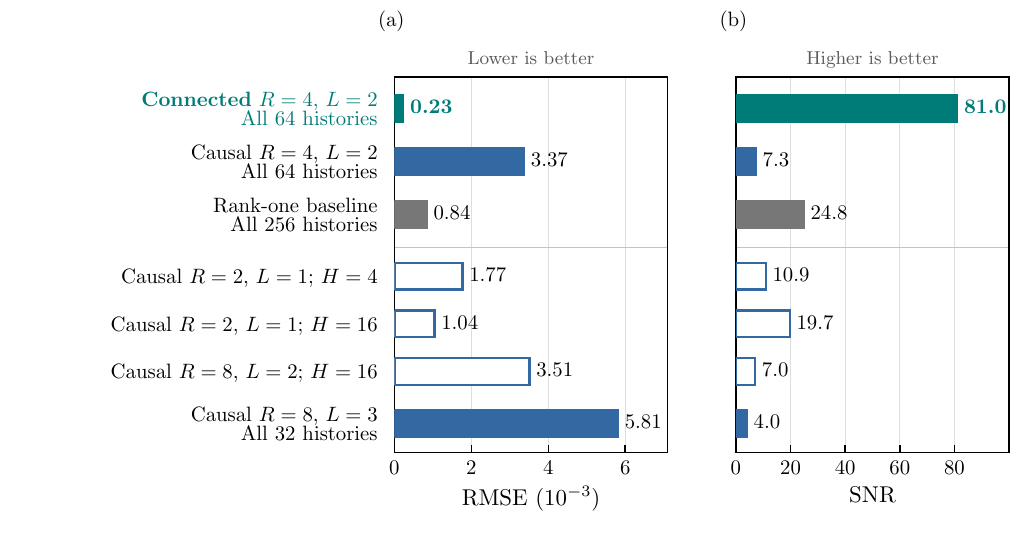}
    \caption{Effect of retaining coherence at selected core--bath contacts for the full second-order OTOCs of the $50$ circuits with $(n,q)=(27,21)$. (a) RMSE and (b) SNR with respect to the untruncated statevector references. For each configuration, $d_E$ (denoted by $R$ in the figure) is the retained bath dimension and $L$ the number of coherent contacts. The upper three rows compare the connected and causal prescriptions at fixed $(d_E,L)=(4,2)$ with the rank-one history average of Eq.~\eqref{eq:exact-history-mean} (gray). The remaining configurations are shown below. Open bars correspond to Sobol averages with budget $H$, while filled bars denote probability-weighted enumeration of all histories. The numerical values and computational resources for $d_E>1$ are given in Table~\ref{tab:boundary-rank}.}
    \label{fig:boundary-rank}
\end{figure*}

Figure~\ref{fig:boundary-rank} and Table~\ref{tab:boundary-rank} show the results for the $50$ circuits with $(n,q)=(27,21)$. Upon retaining two contacts with $d_E=4$ using the connected prescription and summing over the remaining $64$ histories, we obtain an RMSE of $2.3\times10^{-4}$ and an SNR of $81.0$, compared to $8.4\times10^{-4}$ and $24.8$ for the stochastic history average. Thus, by retaining quantum coherence at only two contacts, we reduce the RMSE by a factor of approximately $3.7$ without enlarging the coherent core. The calculation takes $901$ seconds per circuit and requires $0.22$~GB of memory.

Interestingly, at the same retained dimension and number of contacts, the connected prescription yields an RMSE approximately $15$ times smaller than that obtained with causal selection. Increasing the retained dimension and the number of contacts using causal selection does not improve the results for these circuits. This comparison illustrates the benefit of exploiting correlations within the bath when selecting the contacts at which quantum coherence is retained.

\begin{table*}[t]
    \caption{Retaining coherence at selected contacts for the $50$ circuits at $(n,q)=(27,21)$. Here $d_E$ is the retained bath dimension and $L$ is the number of coherent contacts in the forward circuit. The column $H$ gives the Sobol budget or, for enumeration, the number of possible histories summed with their probabilities. The bias is the mean signed discrepancy relative to the exact full correlator. We report the time per circuit and memory in GB. The core coefficients are stored in complex64.}
    \label{tab:boundary-rank}
    \begin{ruledtabular}
    \begin{tabular}{crrlrrrrr}
    & $d_E$ & $L$ & Selection & $H$ & $10^3\RMSE$ & $10^3$ bias & SNR & Time (s) / Memory (GB)\\
    \hline
    A & 2 & 1 & Causal & 4 & 1.77 & $-0.28$ & 10.9 & 27 / 0.18\\
    B & 2 & 1 & Causal & 16 & 1.04 & $+0.19$ & 19.7 & 101 / 0.18\\
    C & 4 & 2 & Causal & 64 (enum.) & 3.37 & $+2.09$ & 7.3 & 979 / 0.23\\
    D & 4 & 2 & Connected & 64 (enum.) & 0.23 & $-0.01$ & 81.0 & 901 / 0.22\\
    E & 8 & 2 & Causal & 16 & 3.51 & $+2.13$ & 7.0 & 440 / 0.32\\
    F & 8 & 3 & Causal & 32 (enum.) & 5.81 & $+3.26$ & 4.0 & 912 / 0.31\\
    \end{tabular}
    \end{ruledtabular}
\end{table*}

\subsection{Effect of finite Pauli averaging on the accuracy of the reference}
\label{app:n40-noise}

To understand how the number of Pauli pairs used to calculate the diagonal contribution affects the SNR, let $K$ denote the number of pairs used in the reference ($K=20$ for the $40$-qubit circuits). If the pairs are sampled independently as in Eq.~\eqref{eq:diag-twirl}, the variance of the reference error $\eta_\ell$ for circuit $\ell$ is
\begin{equation}
    \mathbb E_{\rm P}[\eta_\ell^2]
    =\frac{\operatorname{Var}_{P,P'}[F_\ell(P,P')]}{K},
    \label{eq:pauli-ref-var}
\end{equation}
where $F_\ell(P,P')$ is the expectation value entering Eq.~\eqref{eq:diag-twirl}. Thus, the statistical uncertainty of the reference decreases as $1/\sqrt K$ for independent pairs.

Consider the ideal off-diagonal correlator $\mathsf X$, the CCS prediction $\mathsf Y$, and the finite-Pauli reference $\mathsf X-\eta$ as random variables over the ensemble of circuits and reference realizations. If the reference error has zero conditional mean given the circuit and its sampling is independent of the prediction, then
\begin{equation}
    \rho_{\mathsf Y,\mathsf X-\eta}=\frac{\rho_{\mathsf Y,\mathsf X}}
    {\sqrt{1+\sigma_\eta^2/\sigma_{\mathsf X}^2}},
    \label{eq:pauli-attenuation}
\end{equation}
where $\sigma_{\mathsf X}^2=\operatorname{Var}(\mathsf X)$ and $\sigma_\eta^2=\mathbb E[\eta^2]$. For an exact prediction ($\mathsf Y=\mathsf X$), the SNR against the finite-Pauli reference is approximately $\sigma_{\mathsf X}/\sigma_\eta$ when $\sigma_\eta\ll\sigma_{\mathsf X}$. Combining this with Eq.~\eqref{eq:pauli-ref-var} shows that the number of pairs required to resolve the circuit-to-circuit fluctuations depends on the ratio of the variance of the Pauli estimator to that of the ideal correlators. As this ratio increases, more Pauli pairs are required to achieve the same SNR.

For the $40$-qubit second-order benchmark, the standard deviation of the released off-diagonal reference values is $\sigma_{\rm ref}=9.653\times10^{-3}$. Since the individual Pauli contributions are not available, we examine the sensitivity of the SNR to the reference uncertainty $\sigma_\eta$. Defining $f=\sigma_\eta^2/\sigma_{\rm ref}^2$ and using Eq.~\eqref{eq:snr}, we obtain
\begin{align}
    \SNR_{\rm ideal}(f)&=\left[2\left(1-\frac{1-(2\SNR_{\rm ref}^2)^{-1}}{\sqrt{1-f}}\right)\right]^{-1/2},
    \label{eq:snr-noise-inverse}\\
    \SNR_{\rm lim}(f)&=\left[2\left(1-\sqrt{1-f}\right)\right]^{-1/2}.
    \label{eq:snr-noise-ceiling}
\end{align}
Here $\SNR_{\rm ideal}$ is the inferred SNR of CCS against the ideal correlators, and $\SNR_{\rm lim}$ is the SNR an exact prediction would attain against the finite-Pauli reference. These are population expressions, which we evaluate using the moments of the $50$ circuits as estimates. The first expression is defined for $0\leq f\leq1-\rho_{\mathsf Y,\mathsf X-\eta}^2$.

\begin{figure*}[t]
    \centering
    \includegraphics[width=0.93\linewidth]{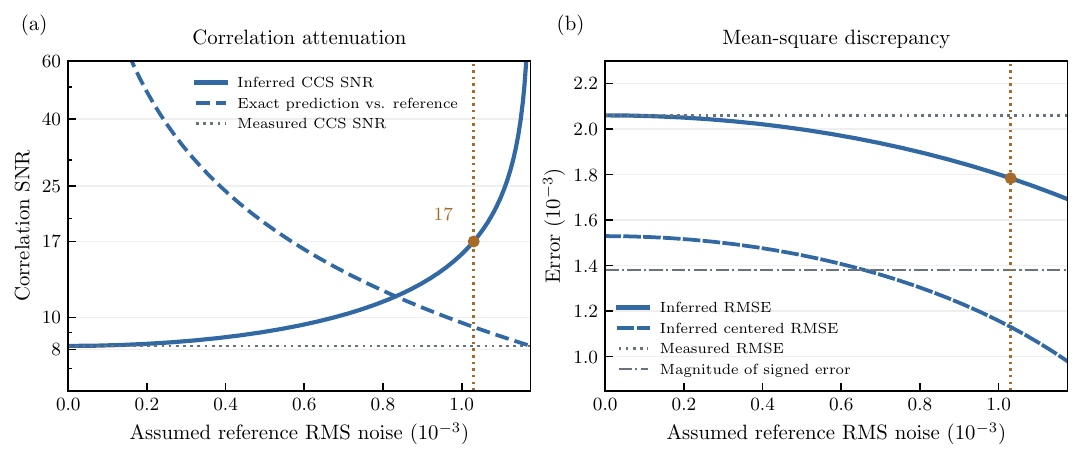}
    \caption{Sensitivity of the $40$-qubit second-order benchmark to the uncertainty of the finite Pauli average in the classical reference. (a) Inferred SNR of CCS against the ideal off-diagonal correlators and SNR of an exact prediction against the finite-Pauli reference, from Eqs.~\eqref{eq:snr-noise-inverse} and \eqref{eq:snr-noise-ceiling}. (b) Corresponding unstandardized and centered RMS discrepancies inferred from Eq.~\eqref{eq:reference-mse}. The measured SNR and RMSE are $8.20$ and $2.06\times10^{-3}$, respectively. The vertical dotted lines indicate the noise level for which the inferred ideal-reference SNR is $17$. All curves are conditional on unbiased independent reference noise and use the measured moments of the $50$ circuit realizations as population estimates. The curves are plotted as functions of the assumed reference uncertainty.}
    \label{fig:n40-reference-noise}
\end{figure*}

As shown in Fig.~\ref{fig:n40-reference-noise}(a), an RMS reference uncertainty of $1.031\times10^{-3}$, approximately $10.7\%$ of $\sigma_{\rm ref}$, would reduce an ideal-reference SNR of $17$ to the measured value of $8.20$. At the same uncertainty, even an exact prediction would have an SNR of approximately $9.35$ against the finite-Pauli reference. The corresponding inferred RMSE, obtained from Eq.~\eqref{eq:reference-mse}, is $1.784\times10^{-3}$ Fig.~\ref{fig:n40-reference-noise}(b). The centered RMS discrepancy in Fig.~\ref{fig:n40-reference-noise}(b) is obtained by subtracting the square of the mean signed discrepancy, $-1.38\times10^{-3}$, from the inferred mean-square discrepancy before taking the square root. The SNR is thus particularly sensitive to the statistical resolution of the reference. These values illustrate the effect of finite Pauli averaging and are not estimates of the actual reference uncertainty.

Finally, if the Pauli realizations are shared between the experiment and the classical reference, the errors in their diagonal contributions can be correlated. Their sampling errors can then partially cancel in the comparison, whereas CCS estimates the diagonal contribution independently. Thus, knowing the individual Pauli contributions and their pairing would allow for a more informative comparison of the predictions and experimental measurements.

\subsection{Control variates for the 65-qubit second-order OTOCs}
\label{app:n65-controls}

Table~\ref{tab:n65-controls} compares the predictions obtained by successively introducing the two refinements described in Sec.~\ref{sec:nested-controls}. All calculations use the same $D=4096$ diagonal estimate and are compared against the experimental data. For $H=4$, including the control variates leads to a substantial increase in SNR, while the improvement associated with the conditional averaging is smaller. Increasing the number of histories to eight or nine does not further improve the agreement with experiment for these controlled calculations. The coefficients are obtained by excluding the circuit being evaluated in Eq.~\eqref{eq:control-covariance}; for the different values of $H$, the short averages in Eq.~\eqref{eq:nested-controls} contain $H$ histories, while the long averages contain $32$ and $16$ histories, respectively.

\begin{table}[t]
    \centering
    \begin{tabular}{lrrr}
        \toprule
        Calculation & $H$ & SNR & RMSE ($10^{-2}$) \\
        \midrule
        Direct & 4 & 1.894 & 2.0460 \\
        Conditional averaging & 4 & 1.917 & 2.0405 \\
        Control variates (fixed coefficients) & 4 & 2.221 & 2.0737 \\
        Conditional averaging and control variates & 4 & 2.240 & 2.0685 \\
        Conditional averaging and control variates & 8 & 2.067 & 2.0620 \\
        Conditional averaging and control variates & 9 & 2.061 & 2.0646 \\
        \bottomrule
    \end{tabular}
    \caption{Comparison of stochastic refinements of the $24$-qubit core for the $50$ off-diagonal second-order OTOCs on $65$ qubits. The last three rows use the covariance estimates excluding the circuit being evaluated. All values use the same unadjusted diagonal subtraction.}
    \label{tab:n65-controls}
\end{table}

These refinements aim to reduce the variance of the stochastic calculation, rather than to account for the correlations neglected by the choice of coherent core. This distinction is also apparent when comparing the CV result with that of the $30$-qubit core in Table~\ref{tab:results}: the latter yields a smaller RMSE despite its lower SNR. Moreover, increasing $H$ aims to reduce sampling uncertainty in the stochastic model but does not guarantee a monotonic improvement of the SNR for a finite set of circuits.

Table~\ref{tab:n65-moments} compares the mean and standard deviation of the correlators across the $50$ circuit realizations. Increasing the coherent core from $30$ to $34$ qubits, while reducing $H$ from $16$ to $4$, brings both quantities closer to the experimental values and reduces the RMSE, despite a decrease in SNR. Conversely, the nested-core calculation yields a higher SNR but larger discrepancies in both moments. The SNR is insensitive to shifts and positive rescalings of the correlators, and thus quantifies the agreement of the standardized fluctuations rather than that of the correlators themselves. These comparisons motivate considering both SNR and RMSE when assessing the agreement with experiment. In the absence of an exact reference, however, neither metric establishes the accuracy of the classical predictions with respect to the ideal correlators.

\begin{table}[t]
    \centering
    \small
    \begin{tabular}{lrrrr}
        \toprule
        Calculation & $10^3\mu$ & $10^3\sigma$ & SNR & $10^3\RMSE$ \\
        \midrule
        Willow & $-6.40$ & $6.85$ & -- & -- \\
        CCS ($q=30$, $H=16$) & $-14.93$ & $15.02$ & $2.030$ & $12.83$ \\
        CCS ($q=34$, $H=4$) & $-13.30$ & $14.29$ & $1.895$ & $11.42$ \\
        Nested CCS ($q=24$) & $-23.22$ & $17.82$ & $2.240$ & $20.68$ \\
        \bottomrule
    \end{tabular}
    \caption{Mean $\mu$ and standard deviation $\sigma$ (with normalization $1/50$) of the off-diagonal second-order OTOCs on $65$ qubits across the $50$ circuit realizations, together with the SNR and RMSE against experiment. The $34$-qubit moments are from the recovered numerical output and are consistent with the archived experimental comparison; direct rescoring of that output against Willow remains to be verified.}
    \label{tab:n65-moments}
\end{table}

\subsection{Finite Pauli averaging for the 65-qubit circuits}
\label{app:n65-diagonal-sampling}

As for the $40$-qubit circuits, we examine how the agreement with the available reference changes when increasing $D$. In a separate calculation from the one reported in Table~\ref{tab:results}, increasing $D$ from $512$ to $1024$, $4096$ and $4608$ gives SNRs against Willow of $2.335$, $2.263$, $2.196$ and $2.193$, respectively. In another calculation, increasing $D$ from $128$ to $512$ gives SNRs of $2.180$ and $2.136$. These are finite-sample comparisons; independent repetitions of the diagonal sampling are needed to quantify the uncertainty of these trends.

To understand why increasing $D$ need not increase the SNR, write the CCS and experimental estimates as $\mathcal C^{(4)}_{\rm off}+\epsilon_C-\delta_C(D)$ and $\mathcal C^{(4)}_{\rm off}+\epsilon_W-\delta_W$, respectively. Here $\delta_C(D)$ and $\delta_W$ denote errors from finite Pauli averaging, while $\epsilon_C$ and $\epsilon_W$ include the remaining errors. Their difference is
\begin{equation}
    \epsilon_C-\epsilon_W-\delta_C(D)+\delta_W.
    \label{eq:n65-reference-discrepancy}
\end{equation}
Although increasing $D$ reduces the conditional sampling variance of the CCS diagonal estimate, it need not reduce the discrepancy in Eq.~\eqref{eq:n65-reference-discrepancy} for a given realization. Furthermore, sampling from an approximate Pauli distribution, as in Sec.~\ref{app:pauli}, introduces an additional systematic error not removed by increasing $D$. Thus, the observed trend does not establish that either the classical or the experimental prediction is closer to the ideal correlator.

\subsection{Refinements of the 95-qubit first-order OTOC calculations}
\label{app:n95-refinements}

We investigate the discrepancy with experiment using several refinements of CCS for the original first-order OTOCs on $95$ qubits. First, for the distributed-block calculation in Sec.~\ref{sec:distributed-blocks}, the pooled block estimate alone gives an SNR of $1.119$, while the equal-weight average with the Walsh-dual estimate gives $1.235$. For comparison, the previously obtained combination of a coherent terminal component and the Walsh dual yields $1.215$. A paired bootstrap over the $50$ circuits gives a $95\%$ interval of $[-0.018,0.142]$ for the difference between the latter and the distributed-block result (distributed blocks minus terminal component). Thus, the small difference between these two estimates is not statistically resolved by this comparison.

In a separate set of calculations, we compare three approximations based on signed reordering with $6144$ pooled histories, a two-seed recurrence calculation, and a hybrid calculation. The first yields an SNR of $1.247$, and equal-weight combinations of these predictions yield SNRs between $1.231$ and $1.239$. Denoting the prediction of method $a$ for circuit $\ell$ by $C_{a,\ell}$ and the measured correlator by $W_\ell$, we calculate the residuals $e_{a,\ell}=C_{a,\ell}-W_\ell$. Their pairwise Pearson correlations lie between $0.992$ and $0.997$. These tests suggest that additional pooling does not resolve the dominant discrepancy in these calculations. However, the residuals may be correlated both because of common systematic errors in the classical predictions and because they share the same experimental reference.

We also examine the effect of retaining additional correlations within the environment. Table~\ref{tab:n95-bath-controls} compares the SNRs for independent bath clusters, a matrix-product-state representation of the entire bath, and a matrix-product-state description of the degrees of freedom contacting the core. For the core sizes and numbers of histories considered here, these refinements do not consistently improve the agreement with experiment. In addition, we compare refinements on the $40$- and $95$-qubit circuits: a multilevel calculation with a ten-qubit core yields an SNR of $2.24$ against the exact $40$-qubit correlators and $1.06$ against the $95$-qubit experimental correlators. In contrast, the signed-reordering calculation yields an SNR of $1.28$ against the exact $40$-qubit correlators, while its pooled $95$-qubit prediction gives $1.247$. Combining predictions using coefficients determined on the $40$-qubit benchmark yields an SNR of only $1.06$ at $95$ qubits. Thus, improvements on the smaller circuits need not translate into improvements in the agreement with experiment at larger sizes.

\begin{table}[t]
    \centering
    \begin{tabular}{rrrr}
        \toprule
        $q$ & Independent clusters & Full-bath MPS & Boundary MPS \\
        \midrule
        20 & 0.687 & 0.741 & 0.746 \\
        24 & 0.768 & 0.747 & 0.733 \\
        \bottomrule
    \end{tabular}
    \caption{SNR against Willow for the $50$ original first-order OTOCs on $95$ qubits using four histories. The independent clusters contain at most four qubits and the MPS calculations use a maximum bond dimension of $16$. The boundary MPS retains $39$--$40$ bath qubits contacting the core.}
    \label{tab:n95-bath-controls}
\end{table}

Together, these tests disfavor finite sampling as the main explanation for the discrepancy of the best-performing pooled predictions. They do not establish convergence to the ideal correlators, since the approximations may neglect similar interference contributions. Nor do they establish the accuracy of the experimental data. The additional ensemble, bath and transfer comparisons above are based on retained campaign summary statistics; their individual prediction arrays are needed for a complete matched uncertainty analysis.

\section{Calculation of Pauli-averaged first-order OTOCs}
\label{app:diagonal-first-order}
\label{app:pauli-first}

For the first-order OTOCs we can exploit the additional structure
introduced by Pauli averaging to reduce the number of degrees of
freedom that need to be propagated jointly. Here we consider averaging
over independent Pauli insertions between successive gates. As in
Sec.~\ref{app:pauli}, averaging over the Pauli insertions removes the
interference between different Pauli components. In the moving
reference frame of Eq.~\eqref{eq:frame}, let $v_j$ denote the gates in
the order in which they act on the backward-evolved butterfly. The
resulting dynamics of the Pauli strings is described by the transition
probabilities
\begin{equation}
    \mathsf T_j(R'|R)=\left|2^{-n}\Tr[R'v_j^\dagger Rv_j]\right|^2.
\end{equation}
Starting from $\widetilde B$, we can thus sample Pauli trajectories
rather than the coefficients of the evolved operator. Defining $\chi_M(R)=+1$ if $M$ and $R$ commute and $-1$ otherwise, we have $\bra{0_n}RMR\ket{0_n}=\chi_M(R)$. The gatewise Pauli-averaged correlator is thus the expectation of $\chi_M(R)$ at the end of the trajectory.

Rather than sampling the entire trajectory, we calculate the influence
of a subset of the gates on the final correlator without resorting to
sampling. To this end, for a sequence of $N_g$ gates we initialize
$d_{N_g}(R)=\chi_M(R)$ and propagate this function backward according to
\begin{equation}
    d_{j-1}(R)=\sum_{R'}\mathsf T_j(R'|R)d_j(R').
    \label{eq:pauli-dual}
\end{equation}
If $d_j$ depends on the Pauli labels of only $q_{\rm P}$ qubits, it can be
represented by a function on $4^{q_{\rm P}}$ configurations, irrespective of the
total system size. We limit the support of this exact contraction to
$q_{\rm P}=12$ qubits and account for the remaining evolution by sampling
Pauli trajectories. Let $j_*$ be the cut at which we stop this contraction and sample the preceding Pauli transitions. The estimator is then
\begin{equation}
    \widehat{\mathcal C}_{\rm diag}^{(2)}
    =\frac{1}{N_{\rm MC}}\sum_{r=1}^{N_{\rm MC}}
    d_{j_*}(R_{j_*}^{(r)}).
\end{equation}
Unlike the sampling of stochastic fields in Eq.~\eqref{eq:estimator},
here the division into two subsystems exploits the dependence of the
correlator on the Pauli labels, rather than the quantum correlations
between the qubits. Moreover, by reordering the transfer maps where
this leaves their product unchanged, we can include additional gates
in the exact contraction without increasing its support.

For the $50$ circuits on $95$ qubits, we obtain an SNR of $7.47$ and an
RMSE of $1.36\times10^{-4}$ using $N_{\rm MC}=262144$ trajectories
per circuit and a Monte Carlo reference obtained with $524288$
trajectories per circuit. Reordering the gates allows us to contract
$72$ relevant gates analytically with the same contraction width and
to reduce the number of sampled trajectories to $N_{\rm MC}=131072$.
Against the same Monte Carlo reference, the reordered calculation yields
an SNR of $11.16$ and an RMSE of $9.15\times10^{-5}$. Comparing the
same predictions with a newer Monte Carlo reference obtained with
$262144$ trajectories per circuit yields an SNR of $20.62$ and an
RMSE of $5.05\times10^{-5}$. Thus, the improvement from $7.47$ to
$11.16$ is assessed against a fixed reference, whereas the SNR of
$20.62$ also reflects a change in the reference.

To quantify the statistical uncertainty of the two reference vectors,
let $s_\ell$ denote the reported standard error of the Monte Carlo
estimate for circuit $\ell$. The root-mean-square standard error,
$\sqrt{\sum_{\ell=1}^{50}s_\ell^2/50}$, is $7.16\times10^{-5}$ for
the original reference and $3.10\times10^{-5}$ for the newer one.
Thus, the newer reference has lower reported sampling errors despite
using fewer trajectories. Neither reference is exact, and an
independent reference with substantially smaller statistical errors
would be required to determine the SNR relative to the ideal
Pauli-averaged correlators more precisely. The median time for
constructing the reordered response and sampling the trajectories is
$2.13$~s per circuit, with a maximum peak resident memory of $612$~MiB.
These timings exclude the calculation of either reference.

In Ref.~\cite{google2025observation}, the experimental SNR of $3.5$
is obtained by comparing measurements averaged over random Pauli
insertions throughout the circuit with the authors' Monte Carlo
simulation. This SNR is then used to estimate the accuracy of the
original correlators, for which ideal reference values are unavailable.
The SNRs of $11.16$ and $20.62$ reported here are comparisons between
classical calculations of the Pauli-averaged correlators, not comparisons
with the experimental measurements. A comparison of the experimental
and CCS predictions against a common, sufficiently precise classical
reference would allow for a more direct assessment of their relative
accuracy.

\section{Instance-resolved errors}
\label{app:instance-errors}

\begin{figure}[htbp]
    \centering
    \includegraphics[width=1\textwidth]{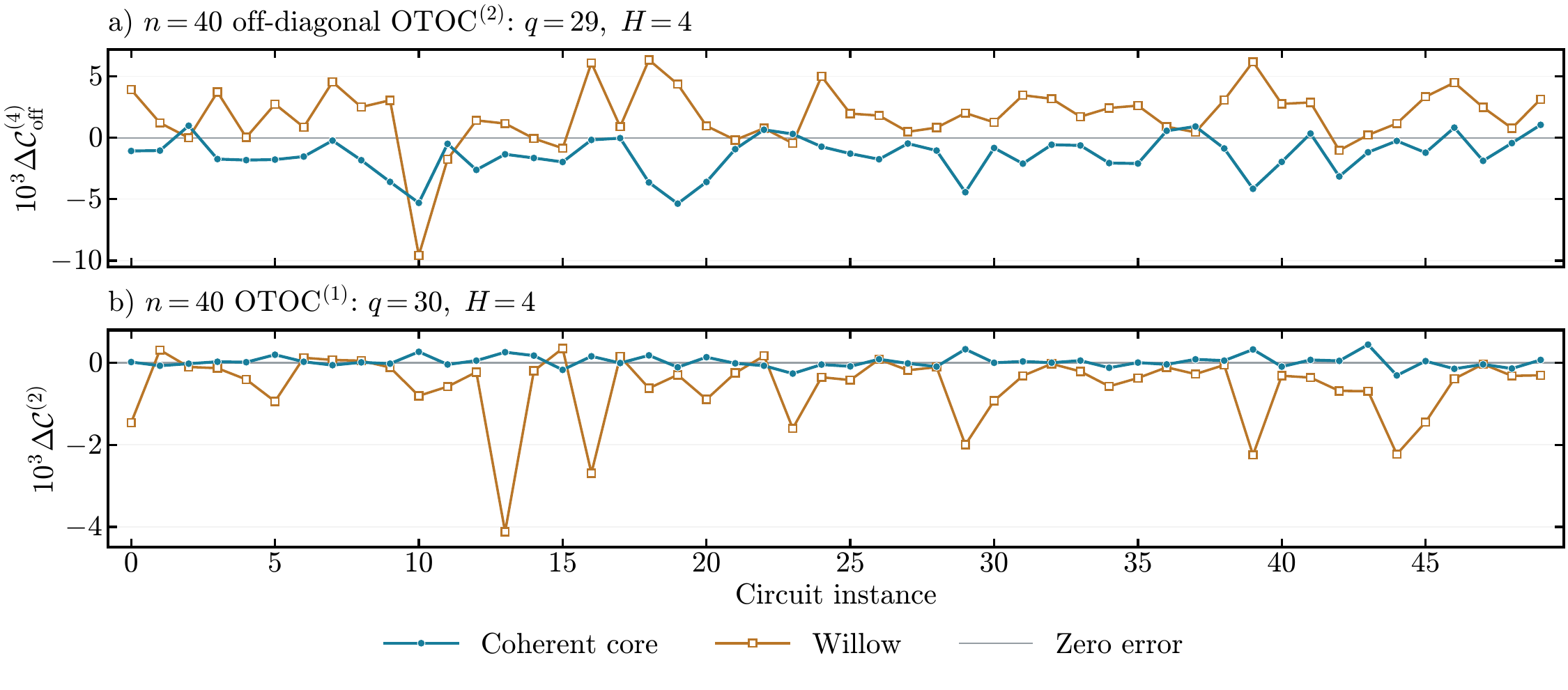}
    \caption{Signed differences with respect to the released classical references for (a) the $40$-qubit off-diagonal second-order OTOCs ($q=29$, $H=4$, $D=16384$) and (b) the $40$-qubit first-order OTOCs ($q=30$, $H=4$). The classical reference in (a) includes finite-Pauli uncertainty. The Willow values are reconstructed from published vector graphics.}
    \label{fig:instance-errors}
\end{figure}

To complement Fig.~\ref{fig:results}, we plot the signed differences $\Delta\mathcal C_\ell=\mathcal C_\ell^{\rm method}-\mathcal C_\ell^{\rm ref}$ for the $50$ circuits of Fig.~\ref{fig:results} and the CCS configurations specified in Fig.~\ref{fig:instance-errors}. The Willow first-order measurements exhibit signal attenuation relative to the classical reference, whereas the CCS residuals remain close to zero. For the off-diagonal second-order OTOCs, the CCS and Willow differences tend towards negative and positive values, respectively. The reference for this observable includes finite-Pauli uncertainty, and the experimental traces are extracted from the vector graphics of Ref.~\cite{google2025observation}.

\section{Complete CPU sweep}
\label{app:complete-results}

Tables~\ref{tab:sweep-exact} and \ref{tab:sweep-experiment} list the $38$ configurations of the original CPU sweep ($35$ complete panels and three partial controls). Here $m$ is the number of circuit instances. For the second-order OTOCs the SNR and RMSE are calculated with $D=4096$, while $\SNR_{16384}$ denotes the alternative subtraction budget. Timings and peak resident memory (RSS) refer to the propagation of the full OTOC alone, with the Pauli subtraction calculated separately and reused across configurations. CPU times are median elapsed wall-clock times per circuit on four threads. The GPU implementation and further core and bath refinements are described in the Methods.

\begin{table}[htbp]
    \centering
    \small
    \setlength{\tabcolsep}{6pt}
\begin{tabular}{rrrrrrrrr}
\toprule
$q$ & Bits & $H$ & $m$ & SNR & $\SNR_{16384}$ & RMSE & CPU runtime (s) & RSS (GiB)\\
\midrule
\multicolumn{9}{l}{\textit{$n=40$ OTOC\,$^{(1)}$}}\\
27 & 8 & 4 & 50 & 4.466 & -- & $4.6\times10^{-4}$ & 37.9 & 0.53\\
28 & 8 & 4 & 50 & 6.345 & -- & $3.0\times10^{-4}$ & 79.9 & 0.80\\
29 & 8 & 4 & 50 & 13.930 & -- & $1.6\times10^{-4}$ & 166.6 & 1.33\\
30 & 8 & 1 & 50 & 6.239 & -- & $3.0\times10^{-4}$ & 88.9 & 2.37\\
30 & 8 & 4 & 50 & 14.261 & -- & $1.4\times10^{-4}$ & 357.4 & 2.39\\
30 & 8 & 8 & 50 & 17.844 & -- & $1.2\times10^{-4}$ & 684.8 & 2.39\\
31 & 8 & 4 & 50 & 17.701 & -- & $1.2\times10^{-4}$ & 709.9 & 4.51\\
\midrule
\multicolumn{9}{l}{\textit{$n=40$ OTOC\,$^{(2)}$}}\\
27 & 8 & 1 & 20 & 2.630 & -- & $6.44\times10^{-3}$ & 12.3 & 0.54\\
27 & 8 & 4 & 50 & 3.053 & 3.130 & $6.74\times10^{-3}$ & 49.2 & 0.54\\
28 & 8 & 1 & 50 & 3.322 & 3.364 & $3.95\times10^{-3}$ & 25.4 & 0.80\\
28 & 8 & 4 & 50 & 6.802 & 7.284 & $2.39\times10^{-3}$ & 104.3 & 0.80\\
29 & 8 & 1 & 50 & 4.908 & 4.832 & $2.56\times10^{-3}$ & 52.7 & 1.34\\
29 & 8 & 4 & 50 & 7.575 & 8.203 & $2.20\times10^{-3}$ & 216.2 & 1.33\\
30 & 8 & 1 & 50 & 5.584 & 5.529 & $2.31\times10^{-3}$ & 109.8 & 2.40\\
30 & 8 & 2 & 50 & 6.394 & 7.226 & $2.35\times10^{-3}$ & 216.9 & 2.40\\
30 & 8 & 4 & 50 & 6.870 & 7.361 & $2.23\times10^{-3}$ & 447.9 & 2.40\\
30 & 8 & 8 & 50 & 6.992 & 7.665 & $2.15\times10^{-3}$ & 914.4 & 2.40\\
30 & 8 & 16 & 50 & 6.718 & 7.560 & $2.18\times10^{-3}$ & 1800.3 & 2.40\\
30 & 16 & 1 & 5 & 6.282 & -- & $3.02\times10^{-3}$ & 80.7 & 4.30\\
31 & 8 & 1 & 50 & 5.718 & 5.782 & $2.34\times10^{-3}$ & 239.1 & 4.52\\
31 & 8 & 4 & 50 & 6.920 & 7.345 & $2.21\times10^{-3}$ & 895.3 & 4.52\\
31 & 16 & 1 & 5 & 6.534 & -- & $2.96\times10^{-3}$ & 172.2 & 8.30\\
\bottomrule
\end{tabular}
    \caption{$40$-qubit benchmarks against the released classical references. For the second-order OTOC the reference includes finite-Pauli averaging. The column $\SNR_{16384}$ gives the score when using $D=16384$ for the subtraction.}
    \label{tab:sweep-exact}
\end{table}

\begin{table}[htbp]
    \centering
    \small
    \setlength{\tabcolsep}{6pt}
\begin{tabular}{rrrrrrrr}
\toprule
$q$ & Bits & $H$ & $m$ & SNR & RMSE & CPU runtime (s) & RSS (GiB)\\
\midrule
\multicolumn{8}{l}{\textit{$n=65$ OTOC$^{(2)}$}}\\
26 & 8 & 1 & 50 & 1.618 & $2.181\times10^{-2}$ & 6.3 & 0.44\\
28 & 8 & 1 & 50 & 1.420 & $2.163\times10^{-2}$ & 28.6 & 0.86\\
28 & 8 & 16 & 50 & 1.961 & $1.370\times10^{-2}$ & 467.7 & 0.84\\
30 & 8 & 1 & 50 & 1.372 & $2.198\times10^{-2}$ & 123.9 & 2.44\\
30 & 8 & 4 & 50 & 1.673 & $1.403\times10^{-2}$ & 499.6 & 2.45\\
30 & 8 & 16 & 50 & 2.030 & $1.283\times10^{-2}$ & 1912.2 & 2.46\\
32 & 8 & 1 & 50 & 1.390 & $1.895\times10^{-2}$ & 541.2 & 8.83\\
32 & 8 & 4 & 50 & 1.859 & $1.203\times10^{-2}$ & 2118.5 & 8.83\\
34 & 8 & 1 & 50 & 1.425 & $1.848\times10^{-2}$ & 1213.9 & 34.33\\
34 & 8 & 4 & 50 & 1.895 & $1.142\times10^{-2}$ & 4762.7 & 34.33\\
\midrule
\multicolumn{8}{l}{\textit{$n=95$ OTOC$^{(1)}$}}\\
26 & 8 & 1 & 50 & 0.730 & $6.355\times10^{-2}$ & 3.7 & 0.47\\
28 & 8 & 1 & 50 & 0.766 & $6.575\times10^{-2}$ & 16.9 & 0.82\\
30 & 8 & 1 & 50 & 0.749 & $1.024\times10^{-2}$ & 80.8 & 2.44\\
30 & 8 & 4 & 50 & 0.825 & $7.18\times10^{-3}$ & 291.1 & 2.46\\
32 & 8 & 1 & 50 & 0.891 & $7.91\times10^{-3}$ & 350.4 & 8.82\\
32 & 8 & 4 & 50 & 0.924 & $4.97\times10^{-3}$ & 1367.3 & 8.84\\
\bottomrule
\end{tabular}
    \caption{Larger-system benchmarks against the released experimental data. Second-order values correspond to the off-diagonal OTOC with $D=4096$.}
    \label{tab:sweep-experiment}
\end{table}

\end{document}